\documentclass[aps,prd,preprintnumbers,nofootinbib,superscriptaddress,longbibliography]{revtex4-2}
\usepackage[utf8]{inputenc}
\usepackage{amsmath}
\usepackage{amssymb}
\usepackage{xspace}
\usepackage{xcolor}
\usepackage{color}
\usepackage{soul}
\usepackage{url}
\usepackage{appendix}
\usepackage{graphicx}
\usepackage{fancyvrb}
\usepackage{setspace}
\usepackage{fontawesome5}
\usepackage{array}[=2016-10-06]
\usepackage{siunitx}
\DeclareSIUnit{\angstrom}{\text{\AA}}
\usepackage{braket}
\usepackage{subcaption}
\usepackage{chemformula}
\usepackage{booktabs}
\usepackage[normalem]{ulem}
\usepackage[colorlinks=true,allcolors=black]{hyperref}
\usepackage[capitalise, english]{cleveref}
\crefformat{equation}{(#2#1#3)} % This removes the "Eq." in front of equation nrs.
\usepackage{bm}
\newcommand\nn{\nonumber}
\newcommand{\newtopic}[1]{\medskip\par\indent{\bf\em #1}}

\allowdisplaybreaks[1]
\def\x{\bm{x}}

\def\k{\bm{k}}
\newcommand{\br}{\bm{r}}

\def\bNg{\bar N_g}
\def\tNg{\widetilde{N}_g}

\def\xHe{x_{\rm He}}
\def\xtot{x_{\rm tot}}

\def\bx{{\bar x}}
\def\bn{{\bar n}}

\def\bng{\bn_g}
\def\bxtot{\bx_{\rm tot}}
\def\bnetot{\bn_e^{\rm tot}}

\VerbatimFootnotes

\usepackage{needspace}
\begin{document}

% \setstretch{1.1}
\title{Morphology of Helium Reionization via the kSZ Effect}

\author{Amalia Madden}
\affiliation{Kavli Institute for Theoretical Physics, Santa Barbara, CA 93106, USA}

\author{Kendrick Smith}
\affiliation{Perimeter Institute for Theoretical Physics, Waterloo, Ontario N2L 2Y5, Canada}

\begin{abstract}
Helium reionization at $z\sim3$ marks one of the last major phase transitions of the intergalactic medium (IGM), driven by quasars that produce bubbles of doubly ionized helium. We show
that these bubbles generate fluctuations in the IGM free-electron distribution that produce a distinctive contribution to the kinematic Sunyaev–Zeldovich (kSZ) effect. We model their contribution to the galaxy--electron power spectrum, $P_{ge}$, using a halo framework that connects quasar luminosities, spectra, lifetimes, and host masses to bubble sizes, and forecast its detectability with upcoming CMB experiments and galaxy surveys. For an optimistic model with quasar parameters consistent with existing observations,
and marginalizing over one common amplitude of the
ordinary-gas background, we forecast signal-to-noise ratios (SNRs) of approximately $10$, $7.5$, $3.5$, and $2.5$ for
MegaMapper/CMB-HD, MegaMapper/Advanced SO, VRO/Advanced SO, and VRO/SO,
respectively, assuming negligible foreground residuals. Such measurements would provide a new avenue for probing the spatial
structure of helium reionization and could inform constraints on quasar properties, complementing Lyman-$\alpha$ forest studies.
\end{abstract}

\maketitle

\tableofcontents

\section{Introduction}
The epoch of reionization marks the transition from a neutral to an ionized intergalactic medium (IGM). Hydrogen reionization was largely complete by a redshift of $z \sim 6$ \cite{Planck2018, Becker2001, McGreer2015}. Helium, however, is thought to have fully ionized later, around $z \sim 3$. This delay is attributed to the different ionizing sources required for the two elements: photons from hot stars can ionize hydrogen, but are not energetic enough to fully ionize helium's second electron, which has a binding energy of 54.4 eV. Instead, helium reionization is thought to result from the harder radiation of quasars. Similarly to hydrogen reionization, this process was likely patchy, driven by localized quasar activity rather than a uniform cosmic transition. The short lifetimes of quasars relative to the overall duration of helium reionization suggest a picture in which bright quasars rapidly ionized large IGM volumes before fading, leaving behind relic bubbles. This work explores how upcoming cosmic microwave background (CMB) experiments and galaxy surveys could directly probe the morphology of this transition.

Our strongest observational evidence for this process comes from He\,II Ly$\alpha$ forest measurements (here He\,II refers to singly ionized helium). The evolution of the effective optical depth, $\tau_{\text{eff,HeII}}$, indicates that helium reionization completed rapidly at $z\simeq2.7$ or later, while the large variance across different quasar sightlines provides evidence for its inhomogeneity \cite{gaikwad2025, Worseck2011}. Further evidence comes from the hydrogen Ly$\alpha$ forest: the inferred IGM thermal history, including a temperature rise toward $z \sim 3$, is consistent with heating from helium reionization \cite{Villasenor_2022, Becker_2010, Calura_2012}, a picture also supported by simulations and thermal-evolution models \cite{Plante_2018, La_Plante_2017, Upton_Sanderbeck_2016}. Despite these successes, the Ly$\alpha$ forest remains a one-dimensional probe, restricted to rare sightlines toward bright quasars. As such, it provides limited information about the three-dimensional structure of reionization—for example the bubble size distribution, their clustering, or their connection to galaxies. This motivates the development of complementary probes sensitive to the spatial structure and redshift evolution of ionized matter in the IGM.

In this work, we propose using kinematic Sunyaev–Zeldovich (kSZ) tomography as such a probe. The kSZ effect arises when CMB photons are Doppler shifted by scattering off of free electrons. During helium reionization, the ionized bubbles left by quasars generate distinctive small-scale fluctuations in the electron distribution that contribute to the kSZ signal. When correlated with a galaxy survey on the same patch of sky, this signal induces a 3-point correlation function (bispectrum) of the form $\braket{\delta_g \delta_g T}$. As shown in \cite{Smith:2018bpn}, the bispectrum peaks in the squeezed limit, where it is sensitive to a product of the galaxy-electron cross power spectrum $P_{ge}$ on small scales and the galaxy-velocity cross power spectrum $P_{gv}$ on large scales. This paper focuses on the contributions to $P_{ge}$. Since wide-field galaxy surveys are most accessible at low redshifts, helium reionization, as opposed to hydrogen, provides a particularly promising target. We show that current and proposed CMB experiments, including Simons Observatory (SO), Advanced Simons Observatory (ASO), and CMB-HD, combined with large-scale galaxy surveys such as the Vera Rubin Observatory (VRO) and MegaMapper, could isolate this signal with high significance in the most favorable cases. This signal is complementary to recent works that have identified alternative CMB-based statistics, including kSZ-based methods, to probe either the global ionization fraction \cite{Hotinli:2022jna} or morphology \cite{AnilKumar:2025tbe, Caliskan:2023yov}.

Beyond investigating the timing and morphology of helium reionization, this approach could open a new window into quasar astrophysics. The kSZ signal is sensitive to quasar luminosities, spectra, clustering, and lifetimes—all key parameters that shape bubble growth and overlap. In addition, since the kSZ effect is sensitive to free electrons regardless of the gas temperature, including diffuse gas in the outskirts of galaxies, it has been suggested as a tool to address the ``missing baryon problem'' \cite{Hern_ndez_Monteagudo_2008, ho2009findingmissingbaryonsusing}, the discrepancy between the amount of baryonic matter predicted in the early universe compared to the significantly lower amount actually observed today. Recent fast-radio-burst dispersion measurements have strengthened the baryon census and shifted emphasis toward determining how those baryons are distributed among halos and the cosmic web \cite{Connor:2024mjg}. At the redshifts of helium reionization, the effect of new contributions to the electron density would generate a systematic that must be modeled if we wish to understand the missing baryon problem.

To make the connection to quasar astrophysics explicit, we build a model that links quasar properties to the ionized bubble field and its observable imprint on the kSZ bispectrum. Starting from the quasar luminosity function---the comoving number density of quasars per luminosity interval---and their spectral energy distribution (SED), we infer the ionizing photon output and corresponding bubble sizes over quasar lifetimes. Quasars are placed in dark matter halos using a halo-occupation prescription, which yields a probability distribution of ionized bubble sizes across the halo population. This connects directly to the small-scale galaxy--electron power spectrum, $P_{ge}$, via the halo model. Finally, we apply the framework of kSZ tomography to forecast the detectability of helium reionization with upcoming surveys.

\begin{figure}[h!]
    \centering
    \includegraphics[width=\linewidth]{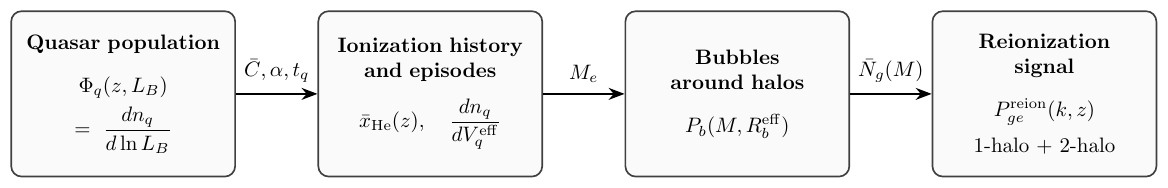}

    \vspace{1.2em}
    {
    \renewcommand{\arraystretch}{1.3}
    \setlength{\tabcolsep}{10pt}
    \begin{tabular}{>{\centering\arraybackslash}m{0.24\textwidth} p{0.61\textwidth}}
        \toprule
        \textbf{Symbol / Term} & \textbf{Definition} \\
        \midrule
        $\Phi_q(z,L_B)=dn_q/d\ln L_B$ & Comoving quasar number density per  logarithmic B-band luminosity at redshift $z$. \\
        $\bar C$ & IGM clumping factor, $\langle (n_e^{\rm ion})^2\rangle/\langle n_e^{\rm ion}\rangle^2$. \\
        $\alpha$ & Far-UV spectral slope of the quasar SED. \\
        $t_q$ & Duration of an individual quasar episode. \\
        $\bar x_{\rm He}(z)$ & Mean fraction of helium that is doubly ionized. \\
        $dn_q/dV_q^{\rm eff}$ & Comoving number density of quasar episodes per effective ionized volume $V_q^{\rm eff}$. \\
        $M_e$ & Minimum halo mass for hosting a quasar. \\
        $P_b(M,R_b^{\rm eff})$ & Probability density of effective bubble radius $R_b^{\rm eff}$ at fixed halo mass $M$, including multiple quasar episodes and overlap corrections. \\
        $\bar N_g(M)$ & Mean number of galaxies in a halo of mass $M$. \\
        $P_{ge}^{\rm reion}(k,z)$ & Reionization contribution to the galaxy--electron cross power spectrum, including 1-halo and 2-halo terms. \\
        \bottomrule
    \end{tabular}}

    \caption{Schematic of the reionization calculation and definitions of its main quantities. The quasar population determines the ionization history and episode volumes; assigning episodes to halos gives the bubble distribution. The halo model combines this distribution with galaxy occupation and spatial profiles to obtain $P_{ge}^{\rm reion}$. The halo-gas contribution $P_{ge}^{\rm gas}$ is modeled separately and added when comparing with the total spectrum.}
    \label{fig:flow_table}
\end{figure}

This pipeline, summarized schematically in Fig.~\ref{fig:flow_table}, shows how each step in the modeling chain---from quasar lifetimes to bubble distributions---imprints distinctive features in $P_{ge}$. Measuring this spectrum thus provides not only a direct probe of the morphology of helium reionization, but also an independent window onto quasar physics, complementary to constraints from the He\,II Ly$\alpha$ forest. The code is available on \href{https://github.com/amaliamadden/HeReionization}{GitHub}.

Throughout, we assume a flat $\Lambda$CDM cosmology with $h=0.678$, $\Omega_m=0.315$, $\Omega_b=0.048$, $\sigma_8=0.816$, $n_s=0.967$, $\sum m_\nu=0.06$ eV, and helium mass fraction $Y_p=0.245$. The linear matter power spectrum $P_{\rm lin}$ is computed with \texttt{CAMB}~\cite{Lewis:1999bs}.
Distances and wavenumbers are comoving unless stated otherwise.

\section{Background evolution}
\label{sec:background}

\begin{figure}[h!]
  \centering
  \begin{subfigure}{0.48\textwidth}
    \centering
    \includegraphics[width=\linewidth]{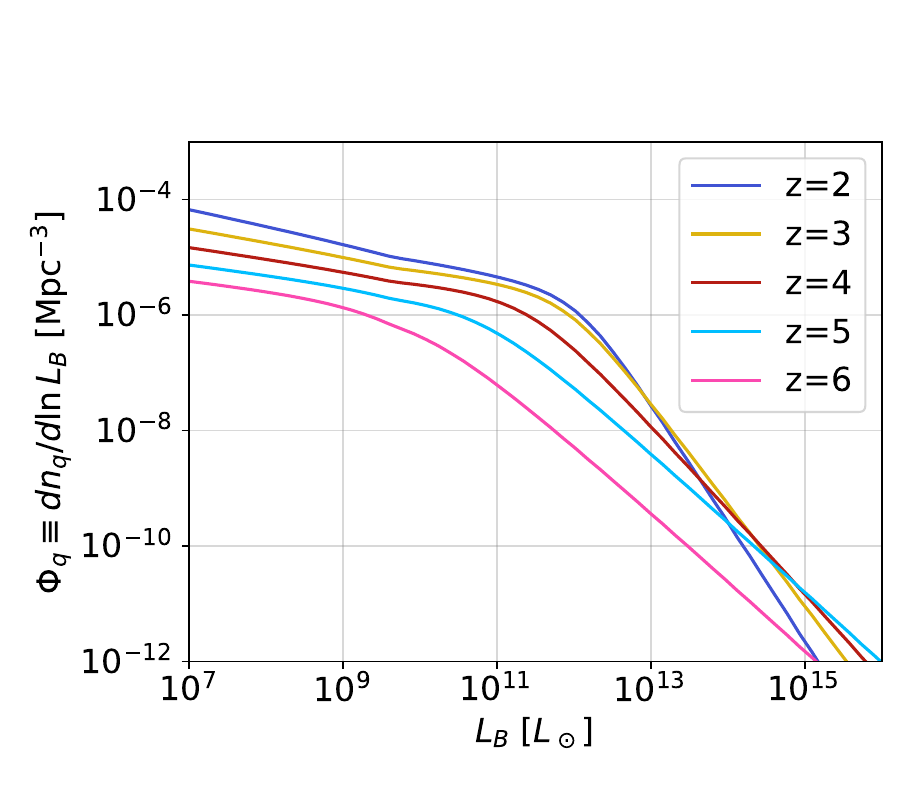}
    \caption{}
    \label{fig:QLF-a}
  \end{subfigure}\hfill
  \begin{subfigure}{0.48\textwidth}
    \centering
\includegraphics[width=\linewidth]{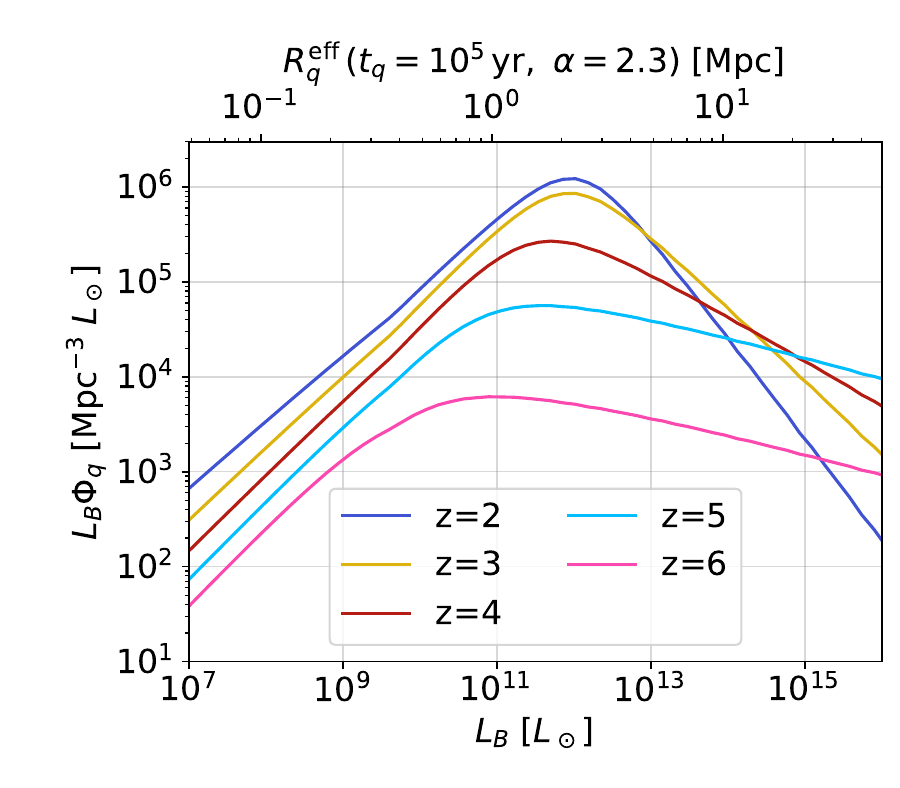}
    \caption{}
    \label{fig:QLF-b}
  \end{subfigure}
  \caption{(a) The QLF in the B-band from \cite{Hopkins:2006fq} at several redshifts. (b) The luminosity-weighted QLF, following \cite{Furlanetto:2007mg}, which traces the contribution of quasars to reionization. The top axis shows the corresponding effective ionization radius $R_q^{\rm eff}$ of a quasar with episodic lifetime $t_q=10^5$ yr and far-UV slope $\alpha=2.3$, assuming it ionizes singly ionized helium.}
  \label{fig:QLF}
\end{figure}

The quasar luminosity function (QLF), $\Phi_q(z,L_B) \equiv dn_q/d\ln L_B$, describes the comoving number density of quasars per unit logarithmic luminosity. Although more recent determinations exist \cite{Shen:2020obl}, we use the model of \cite{Hopkins:2006fq} since it provides a convenient public calculator \cite{HopkinsQLF}. The tabulated QLF is supplied per decade in luminosity and is converted to $dn_q/d\ln L_B$ before integration. The B-band luminosity is defined at the central wavelength of the B-band as
\begin{equation}
    L_B \equiv \nu_{4400\,\text{\AA}}\, L_{\nu}(4400\,\text{\AA}) \, ,
\end{equation}
with $L_{\nu} \equiv \partial L / \partial \nu$ the monochromatic 
luminosity density. Figure~\ref{fig:QLF} shows the QLF in the B-band for a range of redshifts. 

To estimate the ionizing photon output, we also require the quasar SED, which tells us the fraction of radiation output by a quasar of a given luminosity that is sufficiently energetic to ionize He\,II. Our template follows Ref.~\cite{Furlanetto:2007mg}, with an updated slope at $\lambda < 2500$\,\AA\ from \cite{Lusso_2015}:
\[
L_\nu\propto \begin{cases} 
\nu^{-0.3} & 2500\mbox{\AA} < \lambda < 4400\mbox{\AA}  \\
\nu^{-0.61} & 912\mbox{\AA} < \lambda < 2500\mbox{\AA}  \\
\nu^{-\alpha} & \lambda <912\,\mbox{\AA} 
\end{cases}
\] 
The far-UV slope $\alpha$ is uncertain. Lusso et al.\ find a mean $\langle\alpha\rangle=1.7\pm0.6$ \cite{Lusso_2015}. Our fiducial model uses $\alpha=2.3$, within this $1\sigma$ range and favored by the completion redshift of helium reionization in our model (Sec.~\ref{sec:snr}).

For a given quasar, the ionizing photon emission rate is
\begin{align}
    \dot{N}_\gamma &= \int_{\nu_{\rm HeII}}^{\infty} \frac{L_\nu}{h_{\rm P} \nu}\, d\nu \nn \\
    &= \left(\frac{228}{912} \right)^{\alpha} 
       \left(\frac{912}{2500} \right)^{0.61}
       \left(\frac{2500}{4400} \right)^{0.3}
       \frac{L_B \, 4400 \,\mbox{\AA}}{h_{\rm P} c}
       \int_{\nu_{\rm HeII}}^{\infty}
       \left(\frac{\nu}{\nu_{\rm HeII}}\right)^{-\alpha}
       \frac{d \nu}{\nu} 
    \label{eq:Ngammadot} \\
    &= \beta L_B
     \hspace{1.5cm} \mbox{with } 
       \beta = \frac{6.9 \times 10^{54} \, \mbox{s}^{-1}}{10^{12} \ L_\odot}\quad(\alpha=2.3)
       \label{eq:beta_def}
\end{align}
Here $h_{\rm P}$ is Planck's constant and $\nu_{\rm HeII}$ is the He\,II ionization threshold frequency. We can immediately estimate the comoving size of the ionization region generated by a quasar in a background of singly ionized helium:
\begin{equation}
    V_q^{\mathrm{eff}} \approx 49 \,\text{Mpc}^3
    \left(\frac{f_{\rm abs}}{1}
          \frac{t_q}{10^5\,\text{yr}}
          \frac{L_B}{10^{12}L_\odot} \right),
\label{eq:ion_radius}
\end{equation}
for $\alpha=2.3$; the central measured slope $\alpha=1.7$ gives $\beta=2.16\times10^{55}\,{\rm s}^{-1}/(10^{12}L_\odot)$ and $V_q^{\rm eff}\approx153\,{\rm Mpc}^3$. We define $R_q^{\rm eff}\equiv(3V_q^{\rm eff}/4\pi)^{1/3}$. Here $f_{\rm abs}=1$ assumes that all ionizing photons are absorbed by helium. Note that here we have defined the \emph{effective} ionized volume, which corresponds to the total ionized helium content divided by the mean density. In the case that the bubble takes the form of a top-hat with a sharp boundary, this definition coincides with geometric volume. However, we will also consider ``feathered'' profiles without a sharp boundary where the spatial extent of the bubble can be larger than the effective volume here.

The fiducial luminosity $L_B = 10^{12} L_\odot$ corresponds to the peak of reionization power that can be inferred from Fig.~\ref{fig:QLF-b}, the power-weighted luminosity function. For this illustration we adopt $t_q=10^5$ yr, the episodic lifetime used in our optimistic forecasts; we discuss its motivation and explore a broader lifetime range in Sec.~\ref{sec:discussion}. This is the volume of a single episode; the bubbles that enter $P_{ge}$ sum all episodes in a host halo and are larger (Sec.~\ref{ssec:bubble_volume_pdf}). It should also be noted that Eq.~(\ref{eq:ion_radius}) determines the ionization volume of a bubble if it were generated in a background that is not yet doubly ionized; we will consider below how the bubble radius evolves when a single halo hosts multiple generations of quasars, and when bubbles overlap.

The global helium reionization history $\bar x_{\rm He}(z)$ is the average fraction of helium that is doubly ionized. At redshifts of interest, helium is assumed to already be at least singly ionized. Its evolution follows
\begin{equation}
\frac{d\bar x_{\rm He}}{dt} 
  = \left(
  \int d\ln L_B \, \frac{\beta L_B}{\bar n_{\rm He}} \Phi_q(z,L_B) \right)
  - \left( \bar C \mathcal{A}_{\rm B}\, \bar n_e^{\rm ion}(z) (1+z)^3 \, \bar x_{\rm He}(z) \right),
  \label{eq:dxe_dt}
\end{equation}
where $\bar n_{\rm He}$ is the comoving helium number density, $\bar n_e^{\rm ion}(z)$ is the comoving free-electron density, $\bar{C} \equiv \langle (n_e^{\rm ion})^2 \rangle / \langle n_e^{\rm ion}\rangle^2$ is the clumping factor of the IGM, and $\mathcal{A}_{\rm B}=1.53\times10^{-12}\,\mathrm{cm}^3\,\mathrm{s}^{-1}$ is the case-B He\,III recombination coefficient at $T=10^4\,\mathrm{K}$ \cite{Storey1995}. The alternative case-A value is $2.19\times10^{-12}\,\mathrm{cm}^3\,\mathrm{s}^{-1}$; the case choice remains a modeling systematic.

\begin{figure}[h!]
        \centering
        \includegraphics[width=\linewidth]{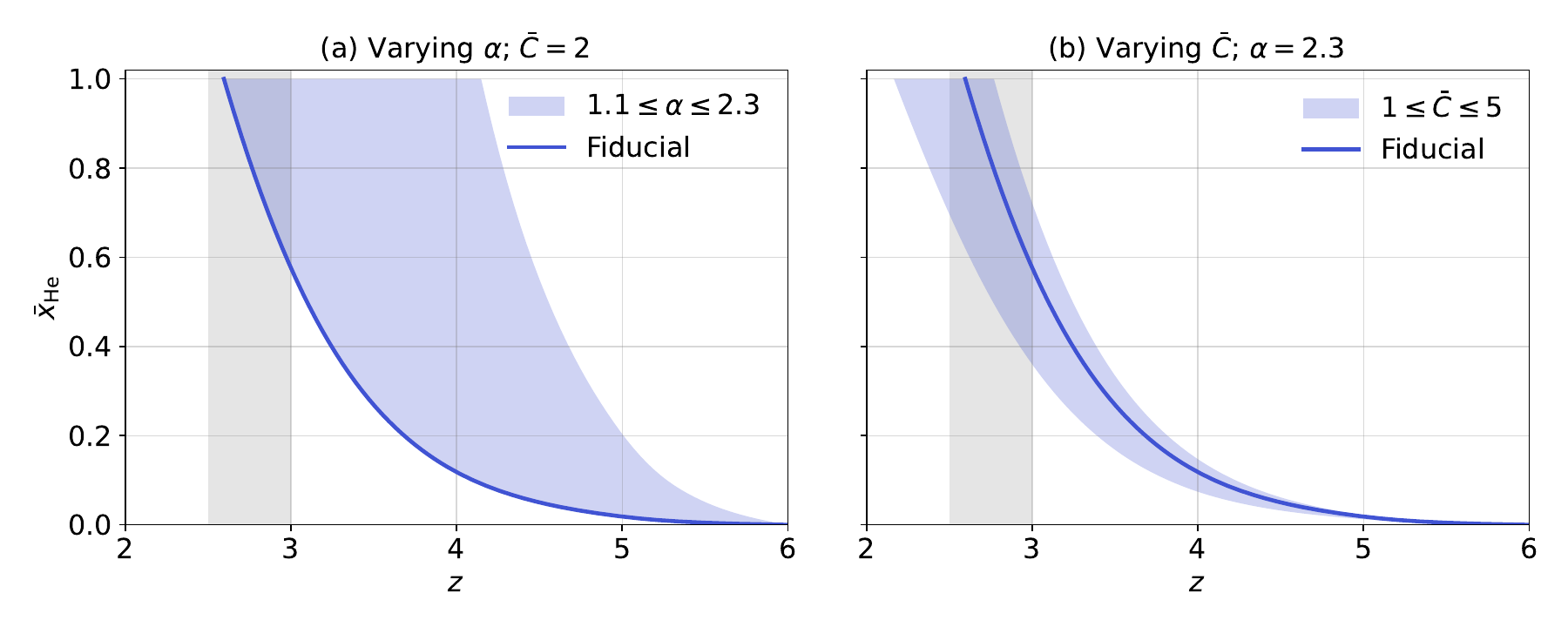}
        \caption{Helium reionization histories with one parameter varied at a time. (a) The blue band spans $1.1\le\alpha\le2.3$ at fixed $\bar C=2$. (b) The blue band spans $1\le\bar C\le5$ at fixed $\alpha=2.3$. The solid line in both panels is the fiducial history, $\alpha=2.3$ and $\bar C=2$. The gray band marks the completion-redshift interval $2.5\le z\le3.0$, bracketing the $z\approx2.7$ inferred from the He\,II Ly$\alpha$ forest; the shaded ranges include histories that complete outside this interval. Softer spectra and stronger clumping both delay reionization. We use the QLF of Ref.~\cite{Hopkins:2006fq} and the case-B coefficient $\mathcal A_{\rm B}=1.53\times10^{-12}\,\mathrm{cm}^3\,\mathrm{s}^{-1}$ at $T=10^4\,\mathrm{K}$.}
        \label{fig:history}
 \end{figure}

Figure~\ref{fig:history} shows how the reionization history changes when the spectral slope $\alpha$ and clumping factor $\bar C$ are varied separately. With $\alpha=1.7$ and $1\le\bar C\le5$, the histories (not shown) complete at $z\simeq3.5$--$3.1$, somewhat earlier than the completion near $z\sim2.7$ suggested by the He\,II Ly$\alpha$ forest \cite{Worseck2011}. Harder spectra or less clumping would make completion earlier still. Within our model, completion at $2.5\le z\le3.0$ requires a softer far-UV spectrum. Among the sampled spectral slopes, for $1\le\bar C\le5$ it is reached only for $\alpha=2.0$ with $\bar C\ge2$, or for $\alpha=2.3$ with $\bar C\le2$. Within this model, the He\,II forest therefore disfavors the central measured slope $\alpha=1.7$, but not its uncertainty range: the softer slopes lie within the $1\sigma$ interval $\alpha=1.70\pm0.61$ of Ref.~\cite{Lusso_2015}. This inference also depends on the assumed QLF, on $f_{\rm abs}=1$, and on the recombination treatment.

\section{Assigning quasars to halos}
\label{sec:quasars_to_halos}

\subsection{Effective bubble volume $V_q^{\rm eff}$ for a single quasar}

 We use a short-lifetime, instantaneous-injection approximation for a quasar episode of luminosity $L_B$. The time $t_0$ denotes the effective injection time assigned to the episode, at which its lifetime-integrated photon budget has been deposited. At later times $t>t_0$, we define the effective comoving bubble volume $V_q^{\rm eff}(t)$ by integrating
\begin{equation}
\frac{dV_q^{\mathrm{eff}}}{dt} = -\bar C \mathcal{A}_{\rm B} \bar n_e^{\rm ion}(z) (1+z)^3 V_q^{\mathrm{eff}}
\hspace{1cm} \mbox{with initial condition\ \ }
 V_q^{\mathrm{eff}}(t_0) = \frac{\beta L_B t_q}{\bar n_{\rm He}}
 \label{eq:dVq_dt}
\end{equation}
Here
$\bar n_e^{\rm ion}(z)=\bar n_{\rm H}+\bar n_{\rm He}[1+\bar x_{\rm He}(z)]$
is the same evolving comoving electron density used in
Eq.~(\ref{eq:dxe_dt}), with $\bar n_{\rm H}$ the comoving hydrogen number density. This is a mean-density approximation to
recombination within the bubble.
In the previous section we introduced the quasar lifetime $t_q$, which we took to be uniform for all quasars, and small compared to cosmological timescales. This timescale separation is the reason for using the impulse approximation above. The solution is conveniently written as
\begin{equation}
V_q^{\mathrm{eff}}(t) = e^{-y(t)+y(t_0)} \gamma L_B
  \hspace{1.5cm} \mbox{where } \gamma \equiv \frac{\beta t_q}{\bar n_{\rm He}} \label{eq:Vq_Luv}
\end{equation}
with $y_0\equiv y(t_0)$ and dimensionless time coordinate
\begin{equation}
y(t) \equiv \bar C \mathcal{A}_{\rm B} \int_{t_i}^t dt' \, \bar n_e^{\rm ion}(z') (1+z')^3.  \label{eq:y_def}
\end{equation}
Here $z'=z(t')$, and $t_i$ is the initial time at $z_i=6$,
where we set $\bar x_{\rm He}(t_i)=0$ and begin the episode population.

\subsection{The quasar halo occupation distribution (HOD) $N(M,V_q^{\rm eff})$}

At time $t$, consider all quasars which have formed at times $t_0 \le t$.
Let $(dn_q/dV_q^{\mathrm{eff}})$ be the comoving number density of such quasars per unit $V_q^{\mathrm{eff}}$.
We can compute $(dn_q/dV_q^{\mathrm{eff}})$ by integrating over the active-quasar QLF $\Phi_q(z,L_B)$, using Eq.\
(\ref{eq:Vq_Luv}) to convert between $V_q^{\mathrm{eff}}$ and $L_B$:
\begin{equation}
\frac{dn_q}{dV_q^{\mathrm{eff}}} = \frac{1}{V_q^{\mathrm{eff}}}\int_{t_i}^t dt_0 \,
\left[ \frac{\Phi_q(z(t_0),L_B)}{t_q} \right]_{L_B = \gamma^{-1} e^{y(t)-y_0} V_q^{\mathrm{eff}}}
\label{eq:dn_dVq}
\end{equation}

We assign quasars to halos with a simple prescription: at time $t$, each quasar formed at $t_0 \leq t$ is randomly placed in a halo with mass $M \geq M_e$, where $M_e$ is the minimum halo mass capable of hosting a quasar. For a halo of mass $M$ at time $t$, let $N(M,V_q^{\mathrm{eff}})$ be the expected number of quasars per unit $V_q^{\mathrm{eff}}$. Then
\begin{equation}
N(M,V_q^{\mathrm{eff}}) = \begin{cases}
  \bar n_h^{-1} (dn_q/dV_q^{\mathrm{eff}}) & \mbox{if } M \ge M_e \\
   0 & \mbox{if } M < M_e 
\end{cases}
 \label{eq:quasar_hod}
\end{equation}
where $\bar n_h = \int_{M_e}^\infty dM\,(dn_h/dM)$ is the number density of halos with $M \ge M_e$. We adopt the Sheth--Mo--Tormen halo mass function~\cite{ShethMoTormen2001} (the \texttt{SMT} option), implemented using the \texttt{hmf} Python package
\cite{murray2013hmfcalconlinetoolcalculating}. Its halo masses use the virial overdensity of Ref.~\cite{BryanNorman1998}. We use this mass definition throughout, together with the matching Sheth--Tormen peak-background-split bias $b(M)$ \cite{ShethTormen1999}.

\subsection{The total bubble volume PDF $P_b(M,V_b^{\mathrm{eff}})$}
\label{ssec:bubble_volume_pdf}

For a fixed halo of mass $M$, the number of quasars in the halo and their associated volumes $(V_q^{\mathrm{eff},\,(1)}$, $V_q^{\mathrm{eff},\,(2)}$, $\cdots)$ are random variables, governed by the quasar HOD $N(M,V_q^{\mathrm{eff}})$ in Eq.~(\ref{eq:quasar_hod}).
Let $V_b^{\mathrm{eff}} = \sum_i V_q^{\mathrm{eff},\,(i)}$ be the total effective bubble volume, with effective radius $R_b^{\rm eff}\equiv(3V_b^{\rm eff}/4\pi)^{1/3}$, and let $P_0(M,V_b^{\mathrm{eff}})$ be the PDF of the random variable $V_b^{\mathrm{eff}}$, normalized to $\int dV_b^{\mathrm{eff}} \, P_0(M,V_b^{\mathrm{eff}}) = 1$.

In Appendix \ref{app:PbR}, we show how $N(M,V_q^{\rm eff})$ leads to the probability distribution $P_0(M,V_b^{\mathrm{eff}})$:
\begin{equation}
P_0(M,V_b^{\mathrm{eff}}) = \int \frac{d\mu}{2\pi} \, e^{i\mu V_b^{\mathrm{eff}}} \left[ \exp\left( \int_{V_{\rm min}}^{V_{\rm max}} dV_q^{\mathrm{eff}} \, N(M,V_q^{\mathrm{eff}})  \big( e^{-i\mu V_q^{\mathrm{eff}}} - 1 \big) \right) \right] \label{eq:P0_def}
\end{equation}
where $\mu$ denotes the Fourier conjugate of $V$, and $V_{\rm min}$ and $V_{\rm max}$ correspond to the volumes ionized by the minimum and maximum quasar luminosities respectively. 

Summing the bubble volumes across halos gives the ionized fraction when overlaps are ignored:
\begin{equation}
x_{\rm micro}^{(0)}(z) \equiv
  \int dM \, dV_b^{\mathrm{eff}} \, \frac{dn_h}{dM} P_0(M,V_b^{\mathrm{eff}}) V_b^{\mathrm{eff}}.
\end{equation}
By construction, this equals the global history $\bar x_{\rm He}(z)$ of Eq.~(\ref{eq:dxe_dt}).
The halo model (see Sec.~\ref{sec:halo_model}) maps a volume sum
$x_{\rm micro}$ to an ionized fraction through the overlap relation
\begin{equation}
\bar x_{\rm He}^{\rm hm}(z) = 1 - \exp\!\big( -x_{\rm micro}(z) \big).
\label{eq:xe_hm_micro}
\end{equation}
Before rescaling, $x_{\rm micro}=x_{\rm micro}^{(0)}$. Thus, setting
$x_{\rm micro}^{(0)}(z)=\bar x_{\rm He}(z)$ leads to an inconsistency. To reconcile this, we introduce a redshift-dependent overlap factor $F(z)$ and rescale all bubble volumes:
\begin{equation}
P_b(M,V_b^{\mathrm{eff}}) = F(z) P_0\big( M,F(z)V_b^{\mathrm{eff}} \big),
  \hspace{1.5cm}
  F(z) \equiv -\frac{\bar x_{\rm He}(z)}{\ln(1-\bar x_{\rm He}(z))}.
  \label{eq:overlap_factor}
\end{equation}
Since $x_{\rm micro}^{(0)}=\bar x_{\rm He}$, this definition gives
\begin{align}
x_{\rm micro}(z) &= \int dM \, dV_b^{\mathrm{eff}} \, \frac{dn_h}{dM} P_b(M,V_b^{\mathrm{eff}}) V_b^{\mathrm{eff}} \nn \\
 &= \frac{\bar x_{\rm He}(z)}{F(z)},
 \label{eq:xe_micro_rescaled}
\end{align}
and substituting into Eq.~(\ref{eq:xe_hm_micro}) gives
\begin{equation}
\bar x_{\rm He}^{\rm hm}(z) = \bar x_{\rm He}(z),
\end{equation}
ensuring consistency between the halo model and the global reionization history. The overlap factor $F(z)$ smoothly decreases from $1$ at the onset of reionization to $0$ at completion, and can be interpreted intuitively as enlarging bubbles to account statistically for the effects of overlaps. We cap the global fraction at $\bar x_{\rm He}=1$.

\begin{figure}[h!]
\centering
\includegraphics[width=0.6\textwidth]{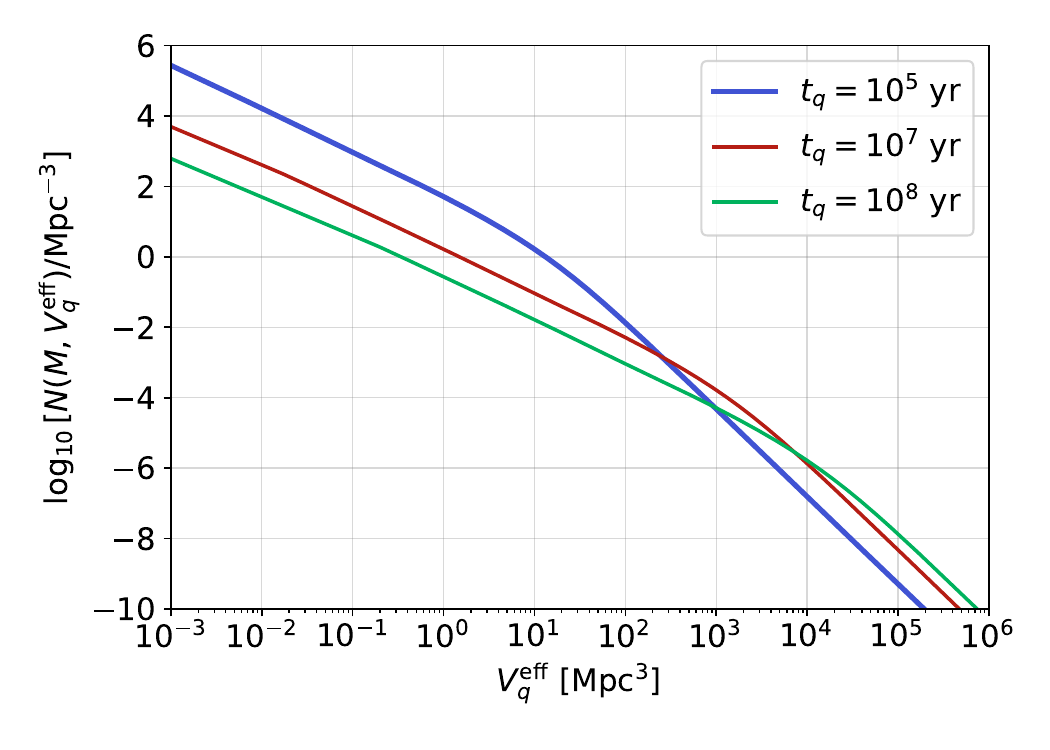}
\caption{The differential mean number of quasar episodes per halo per unit effective volume, $N(M,V_q^{\mathrm{eff}})$, for halos with $M\ge M_e$, determined by the HOD [Eq.~(\ref{eq:quasar_hod})]. All curves use the fixed parameters $M_e=10^{12}M_\odot$, $\bar C=2$, and $\alpha=2.3$. The curves show episodic lifetimes $t_q=10^5$, $10^7$, and $10^8$ yr. The integration spans from $z=6$ to $z=3.5$ and includes recombinations.}
\label{fig:nqV}
\end{figure}

\begin{figure}[h!]
\centering
\includegraphics[width=0.64\textwidth]{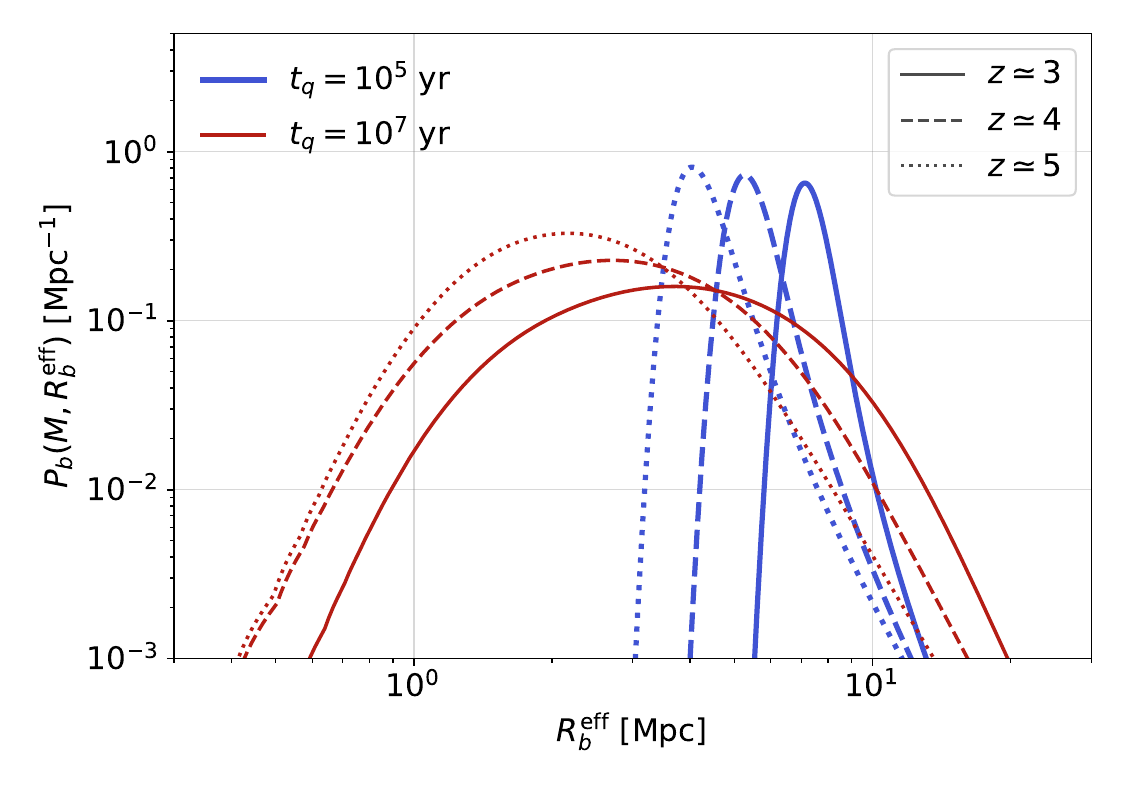}
\caption{The probability density $P_b(M,R_b^{\mathrm{eff}})$ of effective bubble radii, including all quasar episodes, recombinations, and overlap rescaling [Eqs.~(\ref{eq:P0_def}) and (\ref{eq:overlap_factor})]. All curves use the fiducial host-mass threshold $M_e=10^{12}M_\odot$, clumping factor $\bar C=2$, and spectral slope $\alpha=2.3$. The blue curves use the lifetime $t_q=10^5$ yr; red curves show $t_q=10^7$ yr. Solid, dashed, and dotted lines correspond to $z\simeq3,4,$ and $5$, respectively, all before this history completes at $z\simeq2.6$.}
\label{fig:pbR}
\end{figure}

Because the QLF (Fig.~\ref{fig:QLF}) peaks at small luminosities and radii, $N(M,V_q^{\rm eff})$ is also maximized for small ionizing volumes $V_q^{\rm eff}$ (Fig.~\ref{fig:nqV}).  This would suggest that small-radius bubbles are most common. However, by raising the threshold halo mass to host a quasar $M_e$, a smaller number of available halos may host a quasar. It is then more probable for each individual halo above $M_e$ to host multiple generations of quasars, shifting the mean bubble radius to larger values.
The mean bubble volume per host halo follows from Eqs.~(\ref{eq:xe_hm_micro}) and (\ref{eq:xe_micro_rescaled}),
\begin{equation}
\langle V_b^{\rm eff}\rangle=-\frac{\ln(1-\bar x_{\rm He})}{\bar n_h},
\label{eq:mean_bubble_volume}
\end{equation}
and does not depend on $t_q$. For $M_e=10^{12}M_\odot$, $\bar C=2$, and $\alpha=2.3$ it corresponds to $R_b^{\rm eff}\simeq6.5$ Mpc at $z=3.5$. For short lifetimes every host halo contains many small episodes, and the distribution of $R_b^{\rm eff}$ is narrow, whereas for long lifetimes a halo contains few, large episodes, and the distribution is broad, with a tail of large bubbles that holds most of the ionized volume (Fig.~\ref{fig:pbR}).  Large bubbles contribute little power on the scales probed by kSZ tomography, so shorter lifetimes tend to give a larger signal.
This will be discussed further in Secs.~\ref{sec:tomography} and \ref{sec:forecasts}.

\subsection{The bubble profile}
We estimate the thickness of the He\,II ionization transition region using the mean free path of
ionizing photons in a homogeneous IGM. In a uniform medium, the (proper) mean free path of a photon
with frequency $\nu$ is
\begin{equation}
\lambda_{\rm proper}(\nu)
=
\frac{1}{n_{\rm HeII}(z)\,\sigma_{\rm HeII}(\nu)} ,
\end{equation}
where $n_{\rm HeII}(z)$ is the proper He\,II number density outside ionized regions.

For He\,II, the photoionization cross section above threshold is well approximated by
\begin{equation}
\sigma_{\rm HeII}(\nu)
=
1.58\times 10^{-18}
\left(\frac{\nu_{\rm HeII}}{\nu}\right)^3
\ {\rm cm}^2,
\qquad
\nu \ge \nu_{\rm HeII}.
\end{equation}
The threshold value is the hydrogenic $6.30\times10^{-18}\,{\rm cm}^2/Z^2$ for $Z=2$ \cite{Verner1996}.

\begin{samepage}
Assuming that helium outside the bubbles is singly ionized (He\,II), the (comoving) mean free path of a helium-ionizing photon is therefore
\begin{align}
\lambda_{\rm He}(\nu)
&=
\lambda_0(z)
\left(\frac{\nu}{\nu_{\rm HeII}}\right)^3,\\
\lambda_0(z)
&=
0.84
\left(\frac{4}{1+z}\right)^2
{\rm \,Mpc}.
\end{align}
\end{samepage}

By comparison, H\,I-ionizing photons have a much shorter mean free path due
to the larger hydrogen abundance and the lower ionization threshold energy. As a result, the H\,I
ionization front thickness is typically negligible compared to typical H\,II bubble sizes, justifying a sharp
two-phase approximation throughout hydrogen reionization.

From Eq.~(\ref{eq:Ngammadot}), the corresponding photon-number spectrum above threshold scales as
\begin{equation}
\frac{d\dot N_\gamma}{d\nu}
\propto
\frac{L_\nu}{h_{\rm P} \nu}
\propto
\nu^{-(\alpha+1)}.
\end{equation}

Let us define $f \equiv \nu / \nu_{\rm HeII} \geq 1$. The fraction of ionizing photons below $f$ is therefore
\begin{equation}
\mathcal F_\gamma(<f)
=
1 - f^{-\alpha}.
\end{equation}

Defining the median ionizing photon frequency by $\mathcal F_\gamma(<f_{1/2})=1/2$ yields
\begin{equation}
f_{1/2}
=
2^{1/\alpha},
\qquad
\nu_{1/2}
=
2^{1/\alpha}\,\nu_{\rm HeII}.
\end{equation}

\begin{figure}
    \centering
    \begin{subfigure}{0.48\linewidth}
        \centering
        \includegraphics[width=\linewidth]{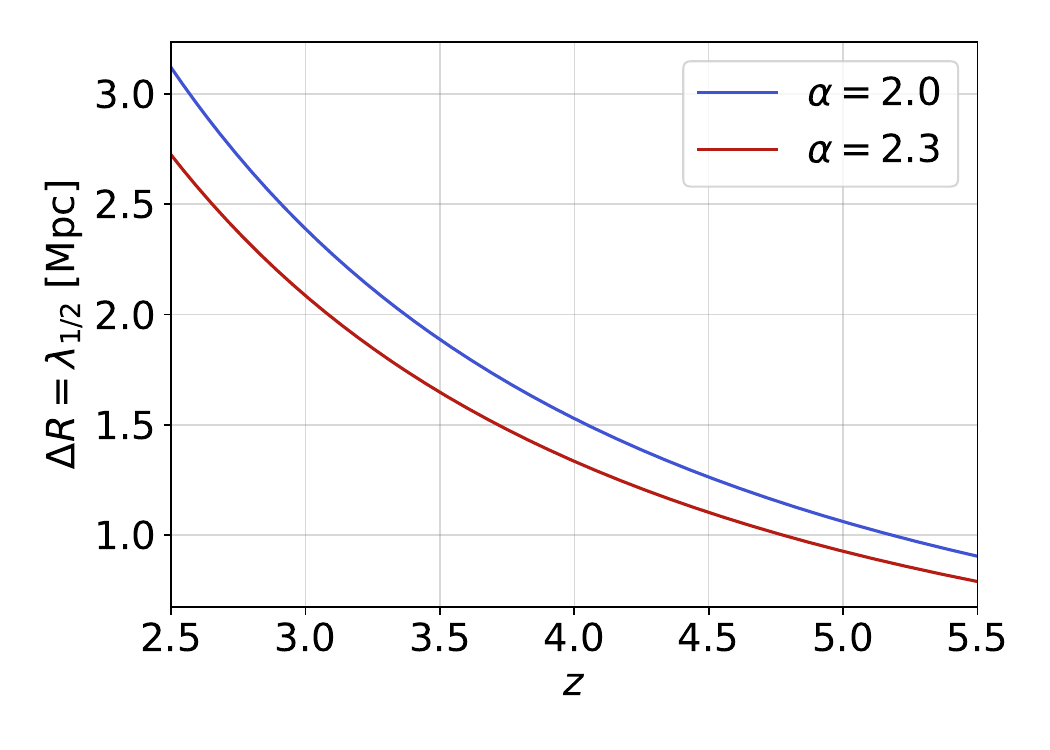}
        \caption{}
    \label{fig:front_thickness_panel}
    \end{subfigure}
    \hfill
    \begin{subfigure}{0.48\linewidth}
        \centering
        \includegraphics[width=\linewidth]{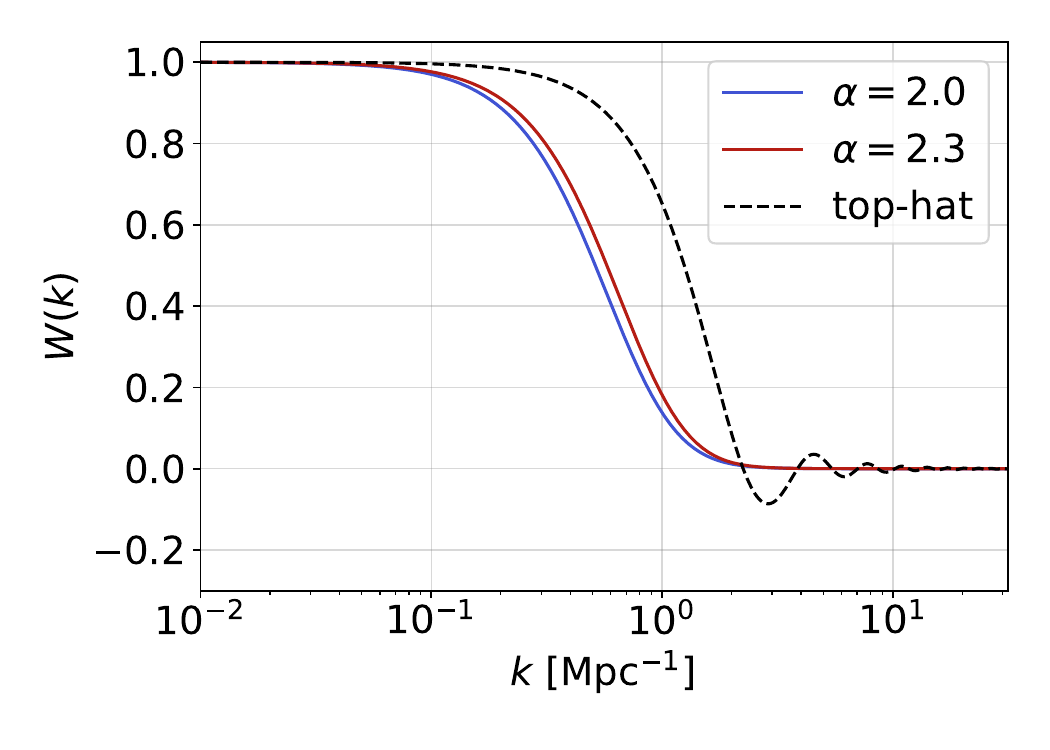}
        \caption{}
        \label{fig:second}
    \end{subfigure}

    \caption{(a) Characteristic thickness of the He\,III ionization front,
    $\Delta R \equiv \lambda_{1/2}$, as a function of redshift for
    different quasar spectral slopes $\alpha$ [see Eq.~(\ref{eq:front_thickness})]. (b) Fourier-space window functions $W(k)$ for ionized regions with effective radius $R_b^{\rm eff} = 2.0$ Mpc at $z = 3.0$. Here $W(k)$ denotes the dimensionless normalized Fourier window. Solid curves show $W_{\tanh}$ for different quasar spectral slopes $\alpha$. Harder spectra (smaller $\alpha$) produce thicker ionization fronts and stronger suppression of power at intermediate scales. The dashed curve shows the corresponding top-hat window $W_{\rm TH}$ for comparison.}
    \label{fig:front_thickness}
\end{figure}

Evaluating the mean free path at this characteristic frequency gives
\begin{equation}
\lambda_{1/2}(z,\alpha)
\equiv
\lambda_{\rm He}(\nu_{1/2})
=
\lambda_0(z)\,2^{3/\alpha}.
\label{eq:front_thickness}
\end{equation}
Thus the characteristic thickness of the He\,II ionization transition region increases for
harder quasar spectra (smaller $\alpha$), as shown in Fig.~\ref{fig:front_thickness_panel}.

To model the finite thickness of He\,III bubble boundaries, we approximate the radial ionization
profile with a smoothed step function. Specifically, we take the He\,III fraction to be
\begin{equation}
x_{\rm He}^{\rm b}(r)
=
\frac{1}{2}\left[1-\tanh\!\left(\frac{r-R_{\rm t}}{\Delta R}\right)\right],
\label{eq:xbdef}
\end{equation}
where $R_{\rm t}$ is the midpoint of the tanh bubble profile and $\Delta R$ sets the width of the transition region.
We adopt the phenomenological width $\Delta R\equiv\lambda_{1/2}(z,\alpha)$,
the characteristic mean free path at the median ionizing frequency of the quasar
spectrum. A physical ionization front also depends on radiative-transfer
hardening, source age and variability, density structure, absorbers, and
recombinations.

We fix the profile midpoint $R_{\rm t}$ by enforcing photon-number (volume) conservation:
\begin{equation}
V_b^{\mathrm{eff}} = \int d^3r\, x_{\rm He}^{\rm b}(r)
\label{eq:vbeff}
\end{equation}
and
\begin{equation}
V(R_b^{\rm eff}) \equiv \frac{4\pi}{3}(R_b^{\rm eff})^3,
\qquad
V_b^{\rm eff}=V(R_b^{\rm eff}).
\end{equation}

In the sharp-boundary limit $\Delta R\ll R_{\rm t}$ this reduces to
$V_b^{\rm eff} \simeq (4\pi/3)R_{\rm t}^3$, recovering the usual top-hat bubble volume. The solution for \(R_{\rm t}\) can become negative when the transition width is large compared to the effective bubble size, i.e. roughly when \(R_b^{\rm eff}\lesssim \Delta R\). In this regime, \(R_{\rm t}\) should not be interpreted as a physical bubble radius. Rather, \(R_{\rm t}<0\) signals a diffuse-blob limit in which the ionization profile is so broad that there is no fully ionized core; equivalently,
\begin{equation}
x_{\rm He}^{\rm b}(0)=\frac12\left[1+\tanh\left(\frac{R_{\rm t}}{\Delta R}\right)\right] < \frac12.
\end{equation}
The effective size \(R_b^{\rm eff}\) remains well defined through the conserved ionized volume, while \(R_{\rm t}\) is best regarded simply as the midpoint parameter of the smoothed profile.

The halo model depends on the bubble profile only through its Fourier-space
window function. We define the normalized tanh bubble window
\begin{equation}
W_{\tanh}(k;R_b^{\rm eff},\Delta R)
\equiv
\frac{4\pi}{V(R_b^{\rm eff})}
\int_0^\infty dr\,r^2\,
x_{\rm He}^{\rm b}(r;R_{\rm t},\Delta R)
\frac{\sin(kr)}{kr},
\label{eq:Wtanh}
\end{equation}
where \(R_{\rm t}\) is determined implicitly by Eq.~(\ref{eq:vbeff}). This normalization gives
\(W_{\tanh}(0)=1\) (Fig.~\ref{fig:second}). The corresponding unnormalized Fourier transform of the profile of a
single bubble is
\begin{equation}
\widetilde{x}_{\rm He}^{\rm b}(k;V_b^{\rm eff},\Delta R)
=
V_b^{\rm eff}
W_{\tanh}(k;R_b^{\rm eff},\Delta R).
\end{equation}

\section{A halo model for reionization bubbles}
\label{sec:halo_model}

% Redshift arguments are suppressed within this section unless needed explicitly.

% \noindent 
In this section we construct a halo-based statistical model of helium reionization bubbles. Our goal is to connect assumptions about halo populations, bubble size distribution, and galaxy occupation to an observable two-point statistic: the galaxy–electron cross power spectrum $P_{ge}(k)$. We first specify a generative procedure for halos, bubbles, and galaxies, then we derive analytic expressions for $P_{ge}(k)$, separating 1-halo and 2-halo contributions.
Throughout this section, we often suppress redshift arguments for brevity.

\subsection{Model Description}
\label{ssec:model_description}

We assume that galaxies, halos, and ionization bubbles can be simulated by the following procedure:

\begin{enumerate}
\item Simulate a Gaussian random field $\delta_{\rm lin}(\x)$.
\item After $\delta_{\rm lin}(\x)$ has been simulated, we simulate Poisson halos with expected number density:
\begin{equation}
\big\langle n_h(M,\x) \, \big| \, \delta_{\rm lin} \big\rangle =
 n(M) \big( 1 + b(M) \delta_{\rm lin}(\x) \big)
\end{equation}
where the notation $\langle \cdots \,|\, \delta_{\rm lin}\rangle$ denotes an expectation at a fixed realization of $\delta_{\rm lin}$. Here $n(M)\equiv dn_h/dM$ is the halo mass function (number per comoving volume per halo mass), and $b(M)$ is the linear bias of halos of mass $M$.

\item After the halo density $n_h(M,\x)$ has been simulated, we simulate the ionization field as follows. Around each halo of mass $M$, we place a spherical bubble whose effective radius $R_b^{\rm eff}$ is drawn from the distribution $P_b(M,R_b^{\rm eff})$, derived in Sec.~\ref{ssec:bubble_volume_pdf}.
For sharp boundaries, the ionization field $x_{\rm He}$ is 1 inside one or more bubbles and 0 outside all bubbles. For the smoothed profiles, the overlap rule will be given by Eq.~(\ref{eq:rule}).

\item Given $n_h(M,\x)$, we simulate the galaxy field as follows. A halo of mass $M$ hosts a central galaxy at its center with probability $N_c(M)$. It can also host a Poisson number of satellite galaxies with mean $N_s(M)/N_c(M)$, whose locations are drawn from the profile $u_g(M,r)$. At fixed halo mass, galaxy occupations and satellite positions are independent of the bubble draws.

\end{enumerate}

\par\noindent
We emphasize that this simulation procedure is a precise description, so the observable $P_{ge}$ is completely determined in principle.

\subsection{Preliminaries and definitions}

As usual in the halo model, we assume that all matter is in halos, if we sum over halos down to arbitrarily small masses.
This implies:
\begin{equation}
\int dM \, n(M) M = \bar\rho_m
 \hspace{0.5cm} \mbox{and} \hspace{0.5cm}
\frac{\int dM \, n(M) M \, b(M)}{\int dM \, n(M) M}= 1
 \label{eq:mean_nb}
\end{equation}
where $\bar\rho_m$ is the mean comoving matter density; in the second relation we have assumed that the mass-weighted halo field is equivalent to the nonlinear density field.

We define the mean electron density $\bn_e^{\rm tot}$ that the gas would have if fully ionized, together with its electron bias $b_e$, by:
\begin{equation}
\bnetot \equiv \int dM \, n(M) N_e(M) 
  \hspace{1.5cm}
b_e \equiv \frac{1}{\bnetot} \int dM \, n(M) N_e(M) \, b(M)
\label{eq:be_def}
\end{equation}
Here $N_e(M)$ is the number of electrons in a halo of mass $M$. Since all matter, including electrons, is assumed to reside in halos, this implies:
\begin{equation}
\bnetot =
\left( 1 - \frac{Y_p}{2} \right) 
  \frac{\Omega_b}{\Omega_m} \frac{\bar\rho_m}{m_p}
  \label{eq:ne_tot}
\end{equation}
where $m_p$ is the proton mass. If we further assume each halo has the cosmic baryon fraction, then
\begin{equation}
N_e(M) =
\left( 1 - \frac{Y_p}{2} \right) \,
\frac{\Omega_b}{\Omega_m} \, \frac{M}{m_p}
 \hspace{1cm} \mbox{and} \hspace{1cm}
 b_e = 1.
 \label{eq:Ne_simple}
\end{equation}
For the halo occupation of galaxies we adopt the HOD form of Refs.~\cite{Smith:2018bpn, Leauthaud2011}:
\begin{equation}
\begin{gathered}
N_c(M) = \frac{1}{2}\,{\rm erfc}\left[\frac{\log_{10}m_*^{\rm thr}-\log_{10}m_*(M)}{\sqrt{2}\,\sigma_{\log m_*}}\right],
\\
N_s(M) = N_c(M)\left(\frac{M}{M_{\rm sat}}\right)^{\alpha_{\rm sat}}e^{-M_{\rm cut}/M},
\qquad
\bNg(M) = N_c(M) + N_s(M).
\end{gathered}
\label{eq:hod}
\end{equation}
Here $m_*(M)$ is the median central stellar mass at halo mass $M$, from the stellar-to-halo mass relation of Ref.~\cite{Behroozi2010}; $m_*^{\rm thr}$ is the stellar-mass threshold of the galaxy sample; and $\sigma_{\log m_*}$ is the standard deviation of $\log_{10}m_*$ at fixed halo mass. The satellite term has slope $\alpha_{\rm sat}$ and mass scales $M_{\rm sat}$ and $M_{\rm cut}$, which are power laws in $M_{\rm thr}$, the halo mass whose median central stellar mass equals $m_*^{\rm thr}$, so that $N_c(M_{\rm thr})=1/2$. Refs.~\cite{Leauthaud2011,Shuntov2022} give the full parameterization. Let $\mathcal N_c$ and $\mathcal N_s$ denote the random central and satellite counts, with means $N_c$ and $N_s$. As in Ref.~\cite{Smith:2018bpn}, a halo hosts satellites only if it hosts a central, so $\langle\mathcal N_c\mathcal N_s\rangle=N_s$ and $\langle\mathcal N_s(\mathcal N_s-1)\rangle=N_s^2/N_c$.

Ref.~\cite{Shuntov2022} fitted the eleven parameters of this model to the clustering and stellar mass functions of COSMOS2020 galaxies in ten redshift bins spanning $0.2<z<5.5$, using virial halo masses and the concentrations of Ref.~\cite{Duffy2008}, as we do. We use the median parameter values reported for each redshift bin. At intermediate redshifts, we interpolate between neighboring measurements, using linear interpolation for most parameters and logarithmic interpolation for the normalizations of $M_{\rm sat}$ and $M_{\rm cut}$. Our adopted $2.6\le z\le5$ interval is covered by the galaxy data used to fit the HOD parameters. However, the concentration relation assumed in that fit was originally calibrated only up to $z=2$ and is therefore extrapolated at higher redshifts \cite{Duffy2008}. The satellite parameters are also poorly constrained above $z\simeq3$ \cite{Shuntov2022}.

We parameterize the galaxy survey by the 3D number density $\bn_g$, and infer $m_*^{\rm thr}$ from the abundance matching relation:
\begin{equation}
\bn_g = \int dM n(M) \bNg(M).
\label{eq:abundance_matching}
\end{equation}
Across our samples at $2.6\le z\le5$, this gives $\log_{10}(m_*^{\rm thr}/M_\odot)\approx9.6$--$10.9$ and $M_{\rm thr}\approx(0.5$--$4.7)\times10^{12}M_\odot$. Satellite fractions are approximately $9$--$15\%$ at $2.6\le z\le3$ and $0.6$--$7\%$ at $3.5\le z\le5$.

\newtopic{Field Definitions}

We take $n_g(\x)$ and $n_h(M,\x)$ to denote the galaxy and halo number density fields:
\begin{align}
n_g(\x) &= \sum_{i\in\rm gal} \delta^3(\x-\x_i) \\
n_h(M,\x) &= \sum_{i\in\rm halo} \delta^3(\x-\x_i) \delta(M-M_i)
\end{align}
We denote the real-space galaxy profile within a halo by $u_g(M,r)$, and likewise the electron profile by $u_e(M,r)$, where both are normalized so that $\int d^3r \, u_{g,e}(M,r)=1$.
Their Fourier-space profiles are defined by:
\begin{equation}
u_g(M,k) = \int d^3\br \, u_g(M,r) e^{i\k\cdot\br}
 \hspace{1.5cm}
u_e(M,k) = \int d^3\br \, u_e(M,r) e^{i\k\cdot\br}
\end{equation}
and normalized so that $u_g(M,k)=u_e(M,k)=1$ at $k=0$.
Under the model assumptions in Sec.~\ref{ssec:model_description}, averaging over galaxy occupations and satellite positions at fixed halo realization gives
\begin{equation}
n_g(\k) = \int dM \, n_h(M,\k) \, \tNg(M,k),
 \label{eq:ng_nh}
\end{equation}
where $\tNg(M,k)\equiv N_c(M)+N_s(M)\,u_g(M,k)$ is the profile-weighted occupation: centrals sit at the halo center, so their normalized Fourier profile is $u_c(k)=1$, while satellites follow $u_g$. At $k\to0$ it reduces to the mean occupation $\bNg(M)$. The cross-spectrum uses this conditional mean because the galaxy and bubble draws are independent at fixed halo realization. 

We define two electron number-density fields: $n_e^{\rm tot}(\x)$ is the electron density the gas would have if fully ionized, and $n_e^{\rm ion}(\x)$ is the free-electron density for the local helium ionization state.
Under the model assumptions in Sec.~\ref{ssec:model_description}, $n_e^{\rm tot}$ and $n_h$ are related by:
\begin{equation}
n_e^{\rm tot}(\k) = \int dM \, n_h(M,\k) \, N_e(M) \, u_e(M,k) 
 \label{eq:ne_nh}
\end{equation}
and $n_e^{\rm ion}$ is given by:
\begin{equation}
n_e^{\rm ion}(\x) = \xtot(\x) \, n_e^{\rm tot}(\x)
 = \big[(1-\epsilon)+\epsilon\xHe(\x)\big] \, n_e^{\rm tot}(\x),
\label{eq:nion_def}
\end{equation}
where $\xHe$ is the doubly ionized helium fraction and $\epsilon$ is the fraction of fully ionized electrons contributed by the second ionization of helium, as defined below.

The ionization field $\xHe(\x)$ is given by the overlap rule
\begin{equation}
\;\;\xHe(\x)\;=\;1-\prod_i\Big[\,1-x_{\rm He}^{\rm b}\big(|\x-\bm{c}_i|\,;R_b^{\mathrm{eff},(i)}\big)\Big]\;,\;\;
\label{eq:rule}
\end{equation}
where $x_{\rm He}^{\rm b}$ is defined in Eq.~(\ref{eq:xbdef}), $\bm{c}_i$ is the center of bubble $i$, and $|\x-\bm{c}_i|$ is the distance to that center.
Specifying $R_b^{\rm eff}$ as a profile argument fixes $R_{\rm t}$ through Eq.~(\ref{eq:vbeff}); the common width $\Delta R$ is implicit here.
% \begin{equation}
% \xHe(\x) = \left\{ \begin{array}{cl}
%  0 & \mbox{ if helium is singly ionized at $\x$} \\
%  1 & \mbox{ if helium is doubly ionized at $\x$}
% \end{array} \right.
% \end{equation}
The total ionization fraction $\xtot(\x)$, or probability that a random electron near $\x$ is ionized, is:
\begin{align}
\xtot(\x) &= \left\{ \begin{array}{cl}
 \frac{1-3Y_p/4}{1-Y_p/2} & \mbox{ if helium is singly ionized at $\x$} \\
  1 & \mbox{ if helium is doubly ionized at $\x$} 
\end{array} \right. \nn \\
 &= (1-\epsilon) + \epsilon \xHe(\x)
  \hspace{1.5cm} \mbox{where } \epsilon \equiv \frac{Y_p/4}{1-Y_p/2} \approx 0.070
  \label{eq:epsilon_def}
\end{align}
Following \cite{Mortonson:2006re}, we will make the approximation that the mean doubly ionized fraction of helium (i.e. the one-point function) $\bar x_{\rm He}$ is given by:
\begin{equation}
\bx_{\rm He} = 1 - \exp\left( -\!\!\int dR_b^{\mathrm{eff}} \, n_b(R_b^{\mathrm{eff}}) V(R_b^{\mathrm{eff}}) \right)
      \hspace{1cm} \mbox{where } n_b(R_b^{\mathrm{eff}}) \equiv \int dM n(M) P_b(M,R_b^{\mathrm{eff}})
\label{eq:xbar_approx}
\end{equation}
where $P_b(M,R_b^{\mathrm{eff}})$ is the probability density per unit effective radius that a halo of mass $M$ hosts an ionization bubble with effective radius $R_b^{\mathrm{eff}} = \left(3 V_b^{\mathrm{eff}} / 4\pi\right)^{1/3}$.
We use the same symbol for the volume and radius densities, with the Jacobian understood: $P_b(M,R_b^{\rm eff})=4\pi(R_b^{\rm eff})^2 P_b(M,V_b^{\rm eff})$. We use the distribution derived in Sec.~\ref{ssec:bubble_volume_pdf}.

\subsection{Two-point statistics}
Let $F,G$ be random fields, with $\delta F\equiv F-\langle F\rangle$ and $\delta G\equiv G-\langle G\rangle$. Galaxy and electron overdensities, in contrast, are divided by their respective means.
We will denote the correlation function $\zeta_{FG}(r)$ by $\langle FG \rangle_r$, and denote the power spectrum $P_{FG}(k)$ by $\langle FG \rangle_k$:
\begin{align}
\big\langle \big( \delta F(\x) \big) \, \big( \delta G(\x+\br) \big) \big\rangle
 &= \big\langle F G \big\rangle_r
 & \mbox{(definition of } \langle F G \rangle_r\mbox{)} \\
\big\langle \big( \delta F(\k) \big) \, \big( \delta G(\k')^* \big) \big\rangle 
 &= \big\langle F G \big\rangle_k (2\pi)^3 \delta^3(\k-\k')
 & \mbox{(definition of } \langle F G \rangle_k\mbox{)}
\end{align}
Our goal is to calculate the power spectrum $P_{ge}(k)$, where by convention the ``g'' refers to the galaxy overdensity field $\delta_g$, and the ``e'' refers to the {\em ionized} electron overdensity field $\delta_e\equiv n_e^{\rm ion}/\bar n_e^{\rm ion}-1$ (not the total electron overdensity field $n_e^{\rm tot}/\bar n_e^{\rm tot}-1$):
\begin{equation}
P_{ge}(k) \equiv \frac{1}{\bar n_g \bar n_e^{\rm ion}} \big\langle n_g n_e^{\rm ion} \big\rangle_k
\label{eq:pge}
\end{equation}

To evaluate Eq.~(\ref{eq:pge}), expand $\delta n_e^{\rm ion}$ to leading order in perturbations:
\begin{align}
\delta n_e^{\rm ion}(\x) 
&=
 \bxtot \big( \delta n_e^{\rm tot}(\x) \big)
  + \big( \delta \xtot(\x) \big) \bnetot  \\
&=
\bxtot \big( \delta n_e^{\rm tot}(\x) \big)
  + \epsilon \, \bnetot \big( \delta \xHe(\x) \big)
\end{align}
where in the first line we have used Eq.~(\ref{eq:nion_def}), and to get to the second we have used Eq.~(\ref{eq:epsilon_def}).
To compute $\langle n_g n_e^{\rm ion} \rangle_r$ we plug this in and expand:
\begin{align}
\big\langle n_g n_e^{\rm ion} \big\rangle_r
  &= \bx_{\rm tot} \big\langle n_g n_e^{\rm tot} \big\rangle_r
    + \epsilon \bn_e^{\rm tot} \big\langle n_g x_{\rm He} \big\rangle_r 
    \label{eq:ge_unred} 
\end{align}

The two-point functions $\big\langle n_h(M) n_h(M') \big\rangle$ and $\langle n_g n_e^{\rm tot} \rangle$ are standard halo model calculations (see e.g.\ \cite{Asgari:2023mej}) that do not involve reionization bubbles, so we omit the details and quote the final results.
The halo-halo two-point function consists of 2-halo and 1-halo terms:
\begin{equation}
\big\langle n_h(M) n_h(M') \big\rangle_k
  = n(M) n(M') b(M) b(M') P_{\rm lin}(k)  + n(M) \delta(M-M')  \label{eq:nh_nh}
\end{equation}
To get $\langle n_g n_e^{\rm tot} \rangle$, we first average over the galaxy draws using Eq.~(\ref{eq:ng_nh}), then use Eq.~(\ref{eq:ne_nh}) to express the electron field in terms of $n_h$.
The result is:
\begin{align}
\big\langle n_g n_e^{\rm tot} \big\rangle_k
  &= \bng \, \bnetot \, \beta_g(k) \beta_e(k) P_{\rm lin}(k) + \left( \int dM \, n(M) \tNg(M,k) N_e(M) u_e(M,k) \right) 
   \label{eq:ng_ne}
\end{align}
where we have defined the bias-like quantities:
\begin{align}
\beta_g(k) &\equiv \frac{1}{\bn_g} \int dM \, n(M) \, \tNg(M,k) \, b(M)
  \label{eq:beta_g} \\
\beta_e(k) &\equiv \frac{1}{\bn_e^{\rm tot}}\int dM \, n(M) N_e(M) \, b(M) u_e(M,k)
  \label{eq:beta_e}
\end{align}
Note that as $k\rightarrow 0$, we have $\beta_g(k) \rightarrow b_g^{\rm HOD}$, the galaxy bias predicted by the halo model, and $\beta_e(k) \rightarrow b_e$, where $b_e$ was defined previously in Eq.~(\ref{eq:be_def}).

The mass integrals above refer to the full halo population. For the
numerical ordinary-gas contribution, we approximate the electron kernel using
Eq.~(\ref{eq:beta_e_gas}) and restrict the 1-halo integral to the mass window in
Eq.~(\ref{eq:pge_gas_1h}). The galaxy kernel and survey number density retain their
full HOD definitions. Contributions outside the adopted mass window are therefore
included approximately in the 2-halo term and neglected in the 1-halo term.

\newtopic{Ionization terms:}

Following \cite{Mortonson:2006re}, we will model the two-point function $\langle n_g \xHe\rangle$ as the sum of 1-halo and 2-halo pieces.
The 1-halo term is the two-point function that would be present if $\delta_{\rm lin}=0$, i.e.\ halos and bubbles are unclustered Poisson sources.
The 2-halo term corresponds to the case where Poisson fluctuations are neglected, and all fields are treated as linearly biased tracers of the large-scale density field $\delta_{\rm lin}$.

We begin by defining the real-space top-hat window $w_{\rm TH}(r;R)$ to be a unit-normalized radius-$R$ bubble of volume $V(R)=4\pi R^3/3$:
\begin{equation}
w_{\rm TH}(r;R) =  \left\{ \begin{array}{cl}
  1/V(R) & \mbox{ if } r \le R \\
  0 & \mbox{ if } r > R
\end{array} \right.
\label{eq:wTH}
\end{equation}
% Its Fourier transform, $W(kR)= \int d^3\br \, W(r/R) e^{i\k\cdot\br}$, can be expressed
% analytically as:
% \begin{align}
% W(kR) &= 3 \, \frac{j_1(kR)}{kR} \nn \\
%  &= 3 \, \frac{\sin (kR) - kR \cos (kR)}{(kR)^3} \nn \\
%  &= 3 \sum_{m=0}^\infty \frac{(-1)^m}{2^m \, m! \, (2m+3)!!} (kR)^{2m}
%  \hspace{1cm} \mbox{(series expansion at $kR \rightarrow 0$)}.
% \end{align}
Its Fourier transform is $W_{\rm TH}(k;R)=3[\sin(kR)-kR\cos(kR)]/(kR)^3$, with $W_{\rm TH}(0;R)=1$. The smooth-profile calculation below uses $W_{\tanh}$ from Eq.~(\ref{eq:Wtanh}).
To get the 1-halo term $\langle n_g x_{\rm He} \rangle^{\rm 1h}$, we average over the galaxy draws using Eq.~(\ref{eq:ng_nh}):
\begin{equation}
\left\langle n_g x_{\rm He}\right\rangle^{\rm 1h}_k
=
(1-\bar{x}_{\rm He})
\int dM\,dR_b^{\rm eff}\,
n(M)\tNg(M,k)P_b(M,R_b^{\rm eff})\,
V(R_b^{\rm eff})
W_{\tanh}(k;R_b^{\rm eff},\Delta R).
\end{equation}
%\begin{align}
%\big\langle n_g x_{\rm He} \big\rangle_k^{1h}
% &= (1-\bx_{\rm He}) \int dM \, dR \, n(M) \bNg(M) P_b(M,R) V(R) W(kR) u_g(M,k)
%\end{align}
This is a new term in $P_{ge}(k)$, which arises because ionization bubbles and galaxies share Poisson fluctuations as they are sourced by the same halos. The 2-halo term is:
\begin{align}
\big\langle n_g x_{\rm He} \big\rangle_k^{\rm 2h} &= \bn_g \, \beta_g(k) \beta_{\rm He}(k) \, P_{\rm lin}(k)
\end{align}
where the bias-like quantity $\beta_{\rm He}(k)$ is defined by:
\begin{equation}
\beta_{\rm He}(k)
=
(1-\bar{x}_{\rm He})
\int dM\,dR_b^{\rm eff}\,
n(M)b(M)P_b(M,R_b^{\rm eff})\,
V(R_b^{\rm eff})
W_{\tanh}(k;R_b^{\rm eff},\Delta R).
 \label{eq:beta_He_new_def}
\end{equation}
To make the normalization of $\beta_{\rm He}$ more intuitive, we define the following bubble biases:
\begin{align}
n_b(R_b^{\rm eff})
&\equiv
\int dM\,n(M)P_b(M,R_b^{\rm eff}),
\\
b_b(R_b^{\rm eff})
&\equiv
\frac{1}{n_b(R_b^{\rm eff})}
\int dM\,n(M)b(M)P_b(M,R_b^{\rm eff}).
  \\
\beta_b(k)
&\equiv
\frac{
\int dR_b^{\rm eff}\,
n_b(R_b^{\rm eff})b_b(R_b^{\rm eff})
V(R_b^{\rm eff})
W_{\tanh}(k;R_b^{\rm eff},\Delta R)
}{
\int dR_b^{\rm eff}\,
n_b(R_b^{\rm eff})V(R_b^{\rm eff})
}.
\end{align}
Using Eq.~(\ref{eq:xbar_approx}), Eq.~(\ref{eq:beta_He_new_def}) can be written as:
\begin{equation}
\beta_{\rm He}(k) = -(1 - \bx_{\rm He}) \ln(1 - \bx_{\rm He}) \, \beta_b(k)
\end{equation}
This expression for $\beta_{\rm He}(k)$ applies for arbitrary $P_b(M,R_b^{\rm eff})$.
However, in our model $P_b(M,R_b^{\rm eff})$ factorizes as the product of a function of $M$ and a function of $R_b^{\rm eff}$.
Then $\beta_{\rm He}(k)$ simplifies: the bubble bias $b_b=b_b(R_b^{\rm eff})$ is independent of $R_b^{\rm eff}$, and
\begin{align}
\beta_{\rm He}(k) &= -(1 - \bx_{\rm He}) \ln(1 - \bx_{\rm He}) \,
  b_b \, \left\langle W_{\tanh}(k)\right\rangle_V
   \\
\left\langle W_{\tanh}(k)\right\rangle_V
&\equiv
\frac{
\int dR_b^{\rm eff}\,
n_b(R_b^{\rm eff})
V(R_b^{\rm eff})
W_{\tanh}(k;R_b^{\rm eff},\Delta R)
}{
\int dR_b^{\rm eff}\,
n_b(R_b^{\rm eff})
V(R_b^{\rm eff})
}.
\end{align}

Summarizing the above results, the power spectrum $P_{ge}(k)$ can be described using the following expressions. We denote the first (halo-gas) term in Eq.~(\ref{eq:pge_final}) by $P_{ge}^{\rm gas}$ and the second (helium-reionization) term by $P_{ge}^{\rm reion}$, so that $P_{ge}=P_{ge}^{\rm gas}+P_{ge}^{\rm reion}$.

\begin{align}
P_{ge}(k) &= \frac{1}{\bar n_g \bn_e^{\rm tot}} 
  \big\langle n_g n_e^{\rm tot} \big\rangle_k 
      + \frac{\epsilon}{\bar n_g \bx_{\rm tot}}  
         \big\langle n_g x_{\rm He} \big\rangle_k 
       \label{eq:pge_final} \\
\big\langle n_g n_e^{\rm tot} \big\rangle_k
  &= \bng \, \bnetot \, \beta_g(k) \beta_e(k) P_{\rm lin}(k) 
   + \left[ \int dM \, n(M) \tNg(M,k) N_e(M) u_e(M,k) \right] \\
   \left\langle n_g x_{\rm He}\right\rangle_k
&=
\bar n_g\,\beta_g(k)\beta_{\rm He}(k)P_{\rm lin}(k)
\nonumber\\*
&\quad+
(1-\bar{x}_{\rm He})
\int dM\,dR_b^{\rm eff}\,
n(M)\tNg(M,k)P_b(M,R_b^{\rm eff})\,
V(R_b^{\rm eff})
W_{\tanh}(k;R_b^{\rm eff},\Delta R).
  \end{align}

\section{kSZ tomography}
\label{sec:tomography}

When a CMB experiment is cross-correlated with a galaxy survey, the kSZ effect can induce the bispectrum $\braket{\delta_g(\bm{k})\delta_g(\bm{k}')T(\bm{\ell})}$. In Ref.~\cite{Smith:2018bpn} the optimal estimator for the bispectrum and its Fisher matrix were calculated in the squeezed limit ($k_L \ll k_S$). The authors found that the bispectrum is proportional to the product $P_{ge}(k_S) P_{gv}(k_L)$, with a nonlinear short mode $k_S$ and a long mode $k_L$ treated in linear theory. An overall normalization can be exchanged between the two power spectra without changing the bispectrum, giving rise to the optical depth degeneracy. The redshift-dependent normalization of the reconstructed velocity--galaxy correlation was previously proposed for constraining the global ionization fraction $\bar x_{\rm He}(z)$ during the epoch of helium reionization \cite{Hotinli:2022jna}.

We follow the formalism of Ref.~\cite{Smith:2018bpn}, where the survey volume is taken to be a periodic 3D box with comoving side length $L$ and volume $V=L^3$, sampled at redshift $z_*$ and time $t_*=t(z_*)$. We use $c=1$ in the kSZ expressions below, restoring $c$ explicitly when converting redshift errors to distances. The transverse coordinates of the box are denoted by $(x,y)$, but the radial coordinate is given by $r$, to avoid confusion with the redshift $z$. The kSZ effect generates a temperature anisotropy in the CMB given by the line-of-sight integral:
\begin{equation}
    \Delta T_{\rm kSZ}(\bm{\theta}) = K_* \int_0^L dr \, q_r \left( \chi_*\bm{\theta} + r \hat{\bm{r}} \right)
\end{equation}
where $q_i(\x) = [1+\delta_e(\x)]\,v_i(\x)$ is the electron momentum field, and $K(z)$ is the kSZ radial weight function:
\begin{equation}
    K(z) = -T_{\rm CMB}\sigma_T \bnetot\,\bxtot(z)e^{-\tau(z)}(1+z)^2,
    \label{eq:K_def}
\end{equation}
where $T_{\rm CMB}$ is the mean CMB temperature, $\sigma_T$ is the Thomson scattering cross section, $\bnetot$ is the fully ionized comoving electron density defined in Eq.~(\ref{eq:ne_tot}), $\bxtot(z)=(1-\epsilon)+\epsilon\bar x_{\rm He}(z)$ is the mean total ionization fraction, and $\tau(z)$ is the optical depth to redshift $z$. Here $\delta_e$ is the ionized electron overdensity, $K_*=K(z_*)$, and $\chi_*=\chi(z_*)$ is the comoving distance to the box. We write the Fourier modes of the temperature field as $T(\bm{\ell})$ and its total angular power spectrum, including noise, as $C_\ell^{TT,\rm tot}$, in temperature-squared units.

The total signal-to-noise ratio (SNR) of $P_{ge}(k_S,z)$ is given by:
\begin{equation}
\mathrm{SNR}^2 = A \int dz \, dk_S\;G(k_S,z)\,P_{ge}(k_S,z)^2
\label{eq:snr_g}
\end{equation}
where we have modified the result of \cite{Smith:2018bpn} to take into account integration over a redshift interval. Here, $A=4\pi f_{\rm sky}$ is the overlapping survey solid angle in steradians, and $G(k_S,z)$ is defined by:
\begin{equation}
G(k_S,z) \equiv \frac{K(z)^2}{12\pi^3 H(z)}\;
         \frac{k_S}{P^{\rm tot}_{gg}(k_S,z)\;C^{TT,\rm tot}_{\ell=k_S\chi(z)}}
         \int dk_L\,k_L^2\,\frac{P_{gv}(k_L,z)^2}{P^{\rm tot}_{gg}(k_L,z)}
         \label{eq:G_spectro}
\end{equation}
where $P_{gg}^{\rm tot}$ is the total galaxy survey auto power spectrum including shot noise, and $(C_\ell^{TT,\rm tot})_{\ell=k_S\chi(z)}$ is the total power spectrum of the CMB experiment including instrumental noise evaluated at a multipole $\ell$ that satisfies the triangle condition $\bm{k}_L + \bm{k}_S +(\bm{\ell}/\chi(z)) =0$ in the squeezed limit.

\begin{samepage}
The quantity $G(k_S,z)$ can be interpreted as ``Fisher information per unit wavenumber and redshift''.
The form (\ref{eq:G_spectro}) of $G(k_S,z)$ neglects redshift-space distortions (RSDs) and photo-$z$ errors for simplicity; see Eq.~(\ref{eq:G_photoz}) for a version of $G(k_S,z)$ that includes them.
\par
\end{samepage}

We now generalize Eq.~(\ref{eq:snr_g}) for the total SNR to other types of
forecasts. First, for a Fisher forecast, we assume that $P_{ge}(k_S,z)$
depends on a set of parameters $\theta_1,\ldots,\theta_N$. The corresponding
$N$-by-$N$ Fisher matrix $F_{ij}$ is given by:
\begin{equation}
F_{ij} = A \int dz \, dk_S\;G(k_S,z)\,
 \frac{\partial P_{ge}(k_S,z)}{\partial\theta_i} \,
  \frac{\partial P_{ge}(k_S,z)}{\partial\theta_j} \label{eq:fisher_g}
\end{equation}
Second, for a bandpower forecast, we assume a fixed value of $P_{ge}$ over a wavenumber bin $k_S^{\rm min} \le k_S \le k_S^{\rm max}$ and a redshift bin $z_{\rm min} \le z \le z_{\rm max}$. Its uncertainty $\Delta P_{ge}$ is then given by
\begin{equation}
\Delta P_{ge} = \left[ A \int_{z_{\rm min}}^{z_{\rm max}} dz \,
 \int_{k_S^{\rm min}}^{k_S^{\rm max}} dk_S \, 
 G(k_S,z) \right]^{-1/2} \label{eq:dpge_G}
\end{equation}

The power spectra $P_{gv}$ and $P_{gg}$ can be evaluated using the halo model \cite{Asgari:2023mej, Smith:2018bpn}. $P_{gv}(k_L)$ is dominated by the 2-halo term, given by:
\begin{equation}
    P_{gv}^{\rm 2h}(k,z) \simeq b_v(z)\, \left( \frac{1}{1+z} \frac{f \,H}{k}\right)b_g(k,z)D^2 P_{\rm lin}(k,0)
\label{eq:pgv2h}
\end{equation}
where $b_v$ is the optical depth bias (we set $b_v=1$), $b_g(k,z)$ is the adopted galaxy bias kernel, $D(z)$ is the linear growth factor, normalized by $D(0)=1$ so that $P_{\rm lin}(k,z)=D^2(z)P_{\rm lin}(k,0)$ and $f$ is the linear growth rate.  Similarly, for the 2-halo term for $P_{gg}$ we have:
\begin{equation}
    P_{gg}^{\rm 2h} = b_g^2(k,z) D^2 P_{\rm lin}(k,0).
    \label{eq:pgg2h}
\end{equation}
Short-mode spectra use $b_g(k_S,z)=\beta_g(k_S,z)$, with $\beta_g$ defined in Eq.~(\ref{eq:beta_g}), for both surveys. For VRO, we also set $b_g(k_L,z)=\beta_g(k_L,z)$ in both long-mode spectra. For MegaMapper, the long-mode spectra retain the tabulated survey bias, which need not equal $b_g^{\rm HOD}$.
The 1-halo term is:
\begin{align}
    P_{gg}^{\rm 1h}
    &= \frac{1}{\bar{n}_g^2}\int_0^\infty \left[2N_s(M)\,u_g + \frac{N_s^2(M)}{N_c(M)}\,u_g^2\right] n(M)\, dM +\frac{1}{\bar{n}_g}.
    \label{eq:pgg1h}
\end{align}
The final term is the discrete shot noise, following the conventions of Ref.~\cite{Asgari:2023mej}. Here $u_g$ is the normalized Fourier transform of the galaxy profile, which we take to be NFW, with the virial concentration--mass relation of Ref.~\cite{Duffy2008}. For $\bNg(M)$ we assume the HOD given by Eqs.~(\ref{eq:hod}) and (\ref{eq:abundance_matching}).
With this convention, $P_{gg}^{\rm tot}=P_{gg}^{\rm 1h}+P_{gg}^{\rm 2h}$ already includes shot noise.

\section{Forecasts}
\label{sec:forecasts}

\subsection{Forecast assumptions and specifications}
\label{sec:exp_params}

We model the temperature noise for each frequency channel as
\begin{equation} N_\ell=\Delta_T^2\exp\left[\frac{\ell(\ell+1)\theta^2_{\rm FWHM}}{8\ln2}\right]\,, \end{equation}
where $\Delta_T$ is the map temperature-noise level and $\theta_{\mathrm{FWHM}}$ denotes the full width at half maximum (FWHM) of the Gaussian beam. In this equation, angles are in radians and $\Delta_T$ is expressed in temperature-radian units; the table values are converted from arcminutes or arcseconds before use.
Table~\ref{tab:cmb_channels} lists the channel specifications for SO, ASO,
and CMB-HD, where the SO and CMB-HD specifications
are taken from Ref.~\cite{Hotinli:2022jna} and ASO from Ref.~\cite{SimonsObservatory2025EnhancedLAT}.
The effective noise and the total CMB
temperature power used in the forecasts are given by the combination:
\begin{equation}
 N_\ell^{\rm eff}=\left[\sum_i N_{\ell,i}^{-1}\right]^{-1},
 \qquad C_\ell^{TT,\rm tot}=C_\ell^{TT,\rm lensed}
 +C_\ell^{\rm kSZ,late}+C_\ell^{\rm kSZ,reion}+N_\ell^{\rm eff}.
 \label{eq:cmb_total_noise}
\end{equation}
Here $C_\ell^{\rm kSZ,late}$ and $C_\ell^{\rm kSZ,reion}$ are the late-time and hydrogen-reionization kSZ spectra.
We take $C_\ell^{TT,\rm lensed}$ and both kSZ spectra from Fig.~1 of Ref.~\cite{Hotinli2021MovingLens}.
These idealized forecasts neglect residual foregrounds and atmospheric noise.

\begin{table}[htbp]
\centering
\setlength{\tabcolsep}{4pt}
\begin{tabular}{rrrrrrr}
\toprule
 & \multicolumn{2}{c}{Beam FWHM} & \multicolumn{4}{c}{Noise RMS [$\mu{\rm K}\,{\rm arcmin}$]} \\
\cmidrule(lr){2-3}\cmidrule(lr){4-7}
Frequency [GHz] & SO/ASO [arcmin] & CMB-HD [arcsec] & SO & ASO baseline & ASO goal & CMB-HD \\
\midrule
39  & 5.1 & 36.3 & 36 & 30  & 23  & 3.4 \\
93  & 2.2 & 15.3 & 8  & 5.3 & 3.8 & 0.6 \\
145 & 1.4 & 10.0 & 10 & 6.6 & 4.1 & 0.6 \\
225 & 1.0 & 6.6  & 22 & 15  & 10  & 1.9 \\
280 & 0.9 & 5.4  & 54 & 35  & 25  & 4.6 \\
\bottomrule
\end{tabular}
\caption{Instrumental channel specifications for SO, ASO, and CMB-HD.
SO and ASO use the same beam widths; the ASO forecasts use the goal noise depths.
ASO specifications are taken from Table~1 of Ref.~\cite{SimonsObservatory2025EnhancedLAT}
for the completed enhanced-LAT survey. SO and CMB-HD specifications are
adopted from Ref.~\cite{Hotinli:2022jna}.}
\label{tab:cmb_channels}
\end{table}

For galaxy surveys, we forecast for both the Vera Rubin Observatory (VRO) and the proposed spectroscopic survey MegaMapper \cite{schlegel2022megamapperstage5spectroscopicinstrument}. We assume an overlap sky fraction $f_{\rm sky}=0.5$ for MegaMapper \cite{Hotinli:2022jna} and
$f_{\rm sky}=0.32$ for VRO \cite{Crenshaw2025}.
For both surveys, we adopt Lyman-break galaxy samples. Absorption by neutral
hydrogen suppresses the ultraviolet flux from these galaxies, producing a
spectral break that shifts through the observed broadband filters with
redshift. Dropout selection uses the resulting colors to identify
high-redshift galaxies.

For MegaMapper, we use the galaxy number densities and biases in
Table~\ref{tab:galaxy_inputs}, taken from Chen et al.'s forecast for
Lyman-break galaxies with $m_{\rm UV}<24.5$~\cite{Chen:2019HighRedshift}.
Between the listed redshifts, we interpolate both quantities linearly. For VRO, we use the Lyman-break galaxy samples that Crenshaw et
al.~\cite{Crenshaw2025} forecast for the ten-year VRO survey. Crenshaw et al.\ model
the $u$-, $g$-, and $r$-dropout samples by combining the ultraviolet
luminosity function of Ref.~\cite{Finkelstein:2022} with empirical
dropout completeness from deep imaging surveys and with VRO depths from
simulated observing strategies. Their model is available as the public
code \texttt{lbg\_tools}~\cite{lbgtools}.

For VRO, we use \texttt{lbg\_tools} to compute the redshift distribution of each
dropout sample with the Year-10 magnitude cuts and depths of
Ref.~\cite{Crenshaw2025}, and normalize each distribution to the
corresponding Year-10 wide-fast-deep number density in their Table~3.
We tabulate $\bar n_g$ every $\Delta z=0.25$ over
$2.5\le z\le5$ and interpolate linearly between these points.
Table~\ref{tab:galaxy_inputs} lists the resulting VRO number densities at selected
redshifts. Summing the dropout distributions assumes disjoint
samples; overlapping selections could double count galaxies and alter the
shot noise.

For both surveys, we choose the stellar-mass threshold $m_*^{\rm thr}$
at each redshift so that our HOD reproduces the adopted galaxy number
density $\bar n_g(z)$ [Eq.~(\ref{eq:abundance_matching})], with the short- and
long-mode bias conventions specified in Sec.~\ref{sec:tomography}.
Above $z=3$, VRO has a higher galaxy density than MegaMapper, since
imaging detects fainter galaxies than spectroscopy. Photometric-redshift
damping of radial modes, described below, can offset this density advantage
when comparing VRO with a spectroscopic survey such as MegaMapper.

\begin{table}[htbp]
\centering
\begin{tabular}{lrrrrrr}
\toprule
$z$ & 2.5 & 3.0 & 3.5 & 4.0 & 4.5 & 5.0 \\
\midrule
MegaMapper $\bar n_g$ & 4.7 & 1.9 & 0.97 & 0.50 & 0.26 & 0.12 \\
MegaMapper $b_g$ & 3.2 & 4.1 & 4.9 & 5.7 & 6.5 & 7.4 \\
\midrule
VRO $\bar n_g$ & 0.33 & 5.3 & 9.4 & 3.9 & 0.40 & 0.19 \\
VRO $b_g^{\rm HOD}$ & 4.4 & 3.5 & 3.5 & 4.2 & 5.9 & 6.7 \\
\bottomrule
\end{tabular}
\caption{Comoving galaxy number densities $\bar n_g$, in units of
$10^{-4}\,{\rm Mpc}^{-3}$, and biases. MegaMapper values are for the
$m_{\rm UV}<24.5$ Lyman-break sample in Table~1 of
Ref.~\cite{Chen:2019HighRedshift}. VRO values are for the summed $u$-, $g$-, and
$r$-dropout samples after ten years of VRO, computed with
\texttt{lbg\_tools}~\cite{lbgtools}. The VRO
bias $b_g^{\rm HOD}=\beta_g(0)$ follows from the HOD matched to these
number densities through Eq.~(\ref{eq:abundance_matching}).}
\label{tab:galaxy_inputs}
\end{table}
We model photometric-redshift errors and redshift-space distortions
following the prescription of Smith et al.~\cite{Smith:2018bpn}.
For VRO we include independent
Gaussian photometric-redshift errors with $\sigma_z=0.03(1+z)$,
following Table~I of Ref.~\cite{Smith:2018bpn}; for MegaMapper we set
$\sigma_z=0$. The linear Kaiser correction accounts for changes in
apparent galaxy clustering caused by coherent galaxy motions shifting
their observed redshifts. We define the redshift-error window $W_z$ and
the long-mode Kaiser factor $\mathcal R_L$ by
\begin{align}
 W_z(k_r,z)&=\exp[-k_r^2\sigma_\chi^2(z)/2],
 \qquad \sigma_\chi=c\sigma_z/H(z),\\
 \mathcal R_L(k_L,\mu,z)&=1+\frac{f(z)}{b_g(k_L,z)}\mu^2,
 \qquad \mu=k_{Lr}/k_L.
\end{align}
Here the subscript $r$ denotes the radial (line-of-sight) component of a
wavevector, and $f=d\ln D/d\ln a$ is the linear growth rate. In the squeezed triangle,
$k_{Sr}=-k_{Lr}$, so both galaxy legs have the same redshift-error window:
$W_z(k_{Sr},z)=W_z(-k_{Lr},z)=W_z(k_{Lr},z)=W_z(k_L\mu,z)$, since $W_z$ depends on
$k_r^2$. The short mode is nearly transverse; we neglect its
redshift-space correction and nonlinear velocity effects. Using the
Poisson shot-noise term $1/\bar n_g(z)$ from Eq.~(\ref{eq:pgg1h}), the
observed spectra entering the covariance are
\begin{align}
 P_{gg,L}^{\rm obs}&=W_z^2\mathcal R_L^2[P_{gg}^{\rm 2h}(k_L,z)
 +P_{gg}^{\rm 1h}(k_L,z)-1/\bar n_g(z)]+1/\bar n_g(z),\\
 P_{gg,S}^{\rm obs}&=W_z^2[P_{gg}^{\rm tot}(k_S,z)-1/\bar n_g(z)]+1/\bar n_g(z),\\
 P_{gv}^{\rm obs}&=W_z\mathcal R_L P_{gv}(k_L,z),
 \qquad P_{ge}^{\rm obs}=W_z P_{ge}(k_S,z).
\end{align}
Here $P_{gg}^{\rm 1h}$ includes the shot-noise term, as in Eq.~(\ref{eq:pgg1h}).

These corrections generalize the quantity $G(k_S,z)$ defined in Eq.~(\ref{eq:G_spectro}), which enters Fisher and SNR forecasts, to
\begin{align}
 G(k_S,z)={}&\frac{K(z)^2}{4\pi^3 H(z)}\,
 \frac{k_S}{C^{TT,\rm tot}_{\ell=k_S\chi(z)}}\;
 \int_0^1 d\mu\,\mu^2
 \int dk_L\,k_L^2\,P_{gv}^2(k_L,z) \, \frac{W_z^4(k_L\mu,z)\,\mathcal R_L^2(k_L,\mu,z)}
 {P_{gg,L}^{\rm obs}\,P_{gg,S}^{\rm obs}}.
 \label{eq:G_photoz}
\end{align}
The angular normalization recovers Eq.~(\ref{eq:G_spectro})
when $\mathcal R_L=1$ and $\sigma_z=0$.

\subsection{Helium detectability and separation from ordinary gas}
\label{sec:gas_fisher}
\label{sec:snr}

We now investigate how well the survey combinations described above could
detect the contribution of helium-reionization bubbles to the total
galaxy--electron power spectrum, $P_{ge}(k,z)$.
The total power spectrum consists of two terms:
\begin{equation}
P_{ge}(k,z) = P_{ge}^{\rm reion}(k,z) + P_{ge}^{\rm gas}(k,z)
\end{equation}
The first term is sourced by helium reionization bubbles and is the main subject of this paper.
The second term is sourced by density fluctuations in the ionized hydrogen gas already present before helium reionization.
We refer to the second term as the ``background'' throughout this section.
In this section, we study not only the SNR of $P_{ge}^{\rm reion}(k,z)$ in isolation, but also whether it can be separated from the background $P_{ge}^{\rm gas}(k,z)$.
%In particular, we
%examine whether differences in their scale and redshift dependence allow
%the helium contribution to be measured even when the background amplitude
%is uncertain.

\begin{figure}[!htbp]
  \centering
  \includegraphics[width=\textwidth]{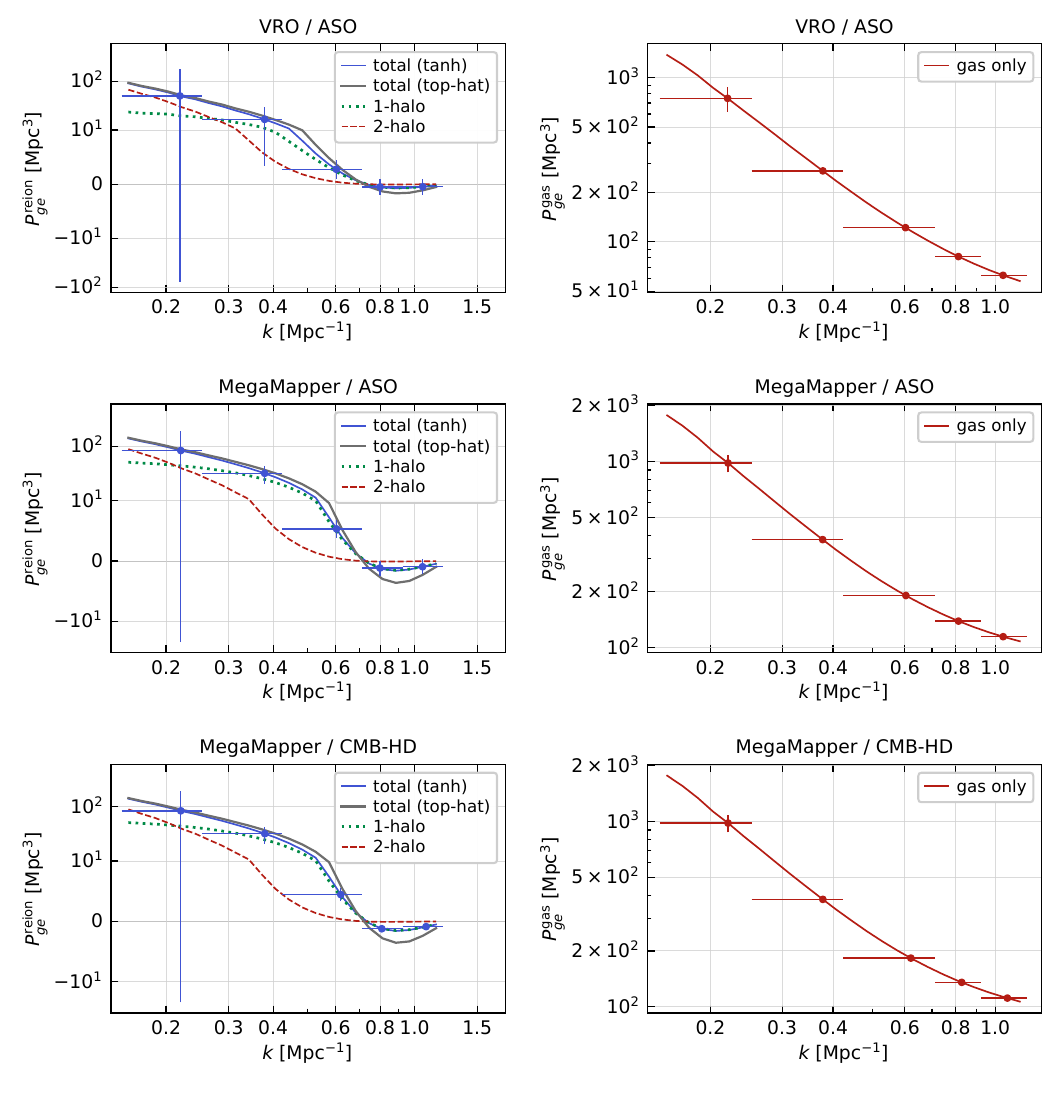}

\caption{Reionization spectrum $P_{ge}^{\rm reion}$ (left) and gas spectrum $P_{ge}^{\rm gas}$ (right) for the
benchmark $\alpha=2.3$, $\bar C=2$, $t_q=10^5$ yr, and
$M_e=10^{12}M_\odot$, averaged over $3.1<z<4.1$.
Rows show VRO/ASO, MegaMapper/ASO, and MegaMapper/CMB-HD.
Left: reionization alone, showing the totals for the tanh (blue solid) and
top-hat (gray solid) profiles. The dotted and dashed curves are the 1-halo
and 2-halo terms of the tanh model, respectively.
Right: gas alone, using the gas templates of App.~\ref{App:pgetot}.
Horizontal bars give five bands spanning $0.15<k<1.2\,\mathrm{Mpc}^{-1}$,
with the highest of four logarithmic bands split in two; vertical bars give $1\sigma$ forecast
errors from Eq.~(\ref{eq:dpge_G}), including the redshift responses
of Sec.~\ref{sec:exp_params}.}
\label{fig:Pge_grid}
\end{figure}

\begin{figure}[htbp]
\centering
\begin{subfigure}{0.45\textwidth}
\includegraphics[width=\linewidth]{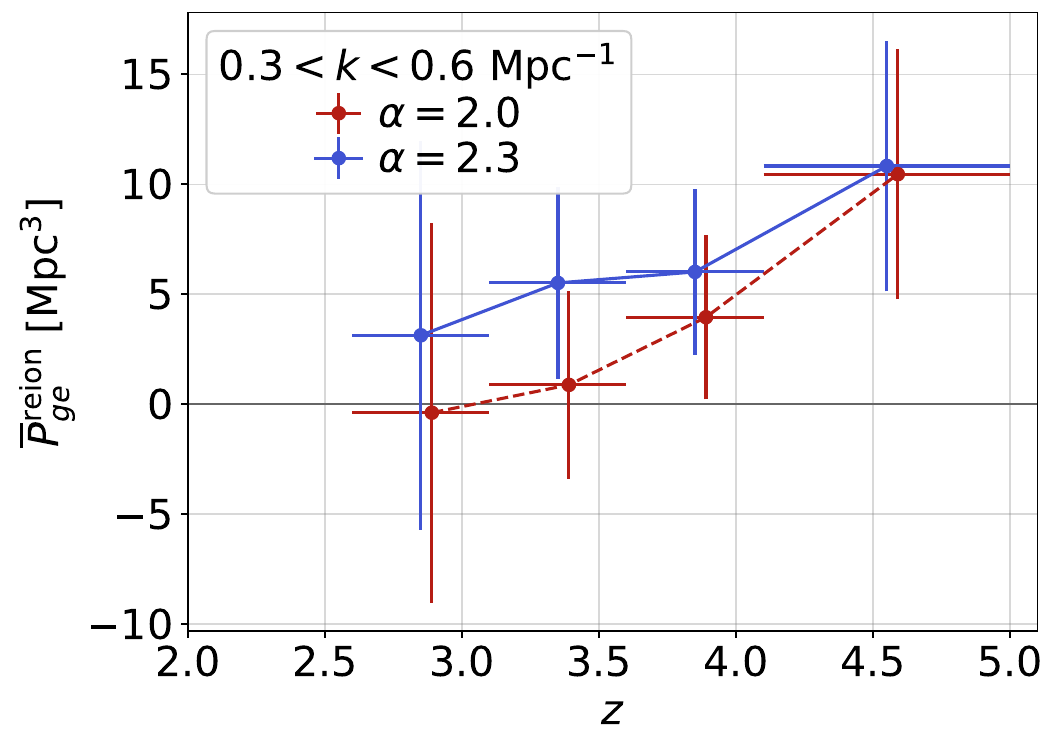}
\caption{VRO / ASO}
\end{subfigure}
\begin{subfigure}{0.45\textwidth}
\includegraphics[width=\linewidth]{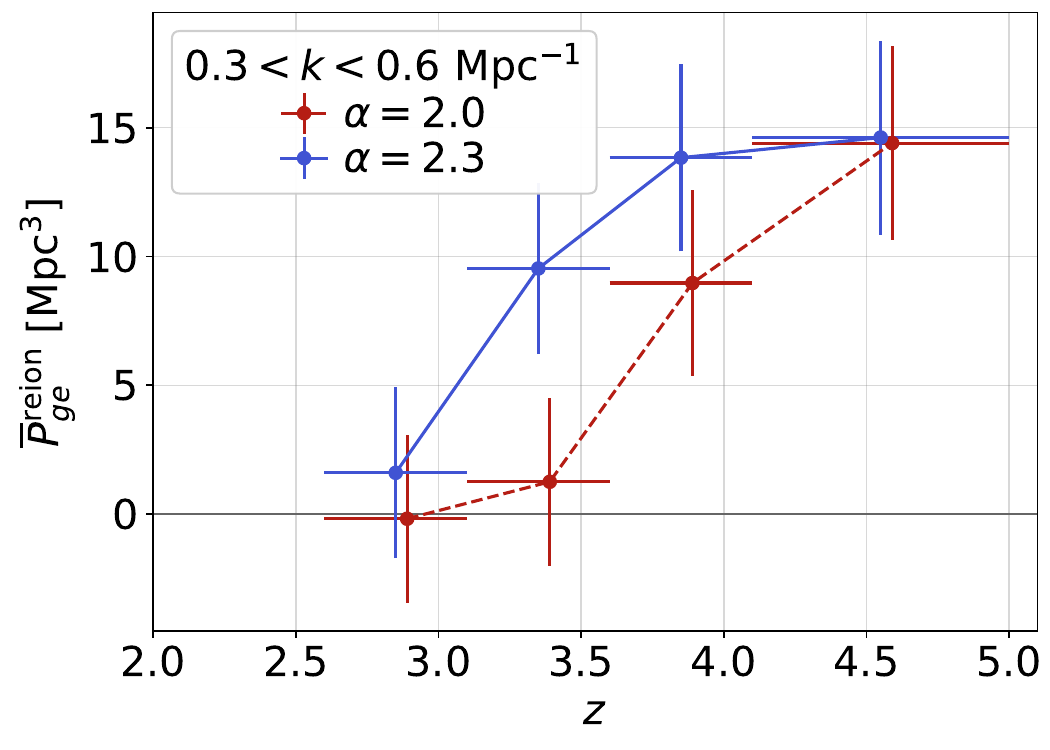}
\caption{MegaMapper / ASO}
\end{subfigure}
\par\medskip
\begin{subfigure}{0.45\textwidth}
\includegraphics[width=\linewidth]{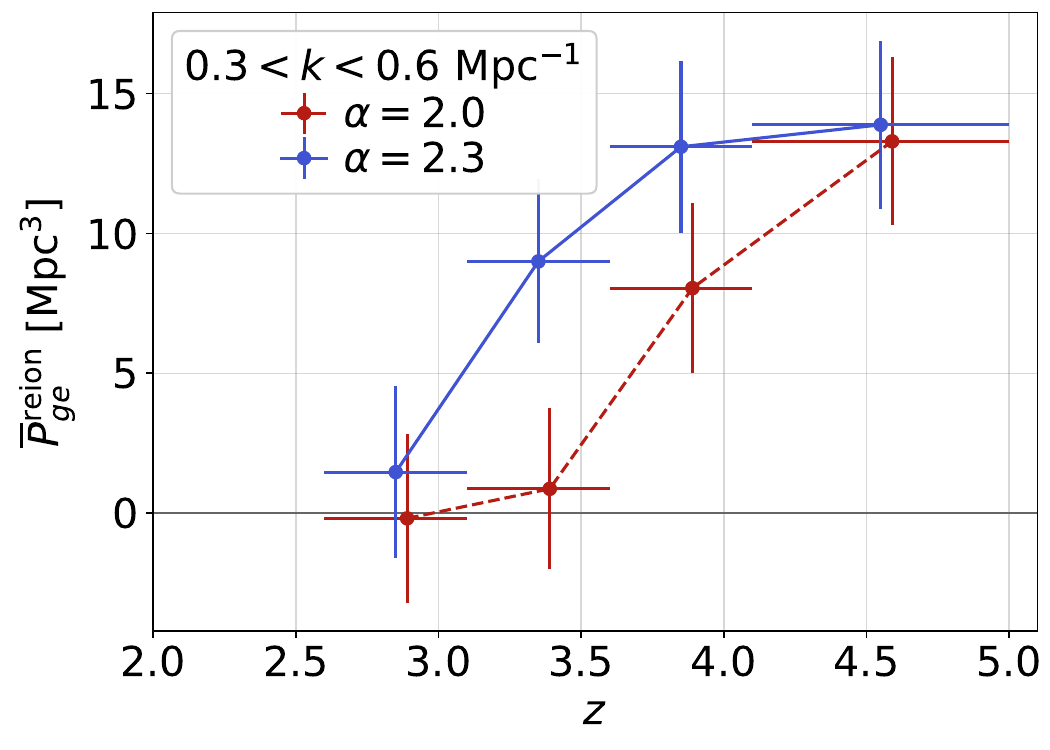}
\caption{MegaMapper / CMB-HD}
\end{subfigure}
\caption{Redshift dependence of $\bar P_{ge}^{\rm reion}$, the reionization signal
averaged over $0.3<k<0.6\,\mathrm{Mpc}^{-1}$ for $\alpha=2.0$ and $2.3$.
Other parameters match Fig.~\ref{fig:Pge_grid}.
Horizontal bars give the redshift bins $2.6<z<3.1$, $3.1<z<3.6$,
$3.6<z<4.1$, and $4.1<z<5.0$; vertical bars give $1\sigma$ forecast errors.}
\label{fig:pge_z_sweep}
\end{figure}

In Fig.~\ref{fig:Pge_grid}, we show the scale dependence of the
reionization contribution $P_{ge}^{\rm reion}(k,z)$, calculated in
Sec.~\ref{sec:halo_model} and summarized in Eq.~(\ref{eq:pge_final}), together
with its forecast measurement uncertainties from Eq.~(\ref{eq:dpge_G}).
The left panels show the helium-reionization contribution alone, while the
right panels show the ionized-gas background alone. 
Our modeling of the background is described in Appendix~\ref{App:pgetot},
and is based on gas profile fits in the SIMBA simulations due to Sorini 
et al.~\cite{Sorini:2024qkh}.
For the reionization contribution, we compare the tanh bubble
profile (blue solid) of Eq.~(\ref{eq:xbdef}), which has a gradual transition in the
He\,III fraction, with the top-hat profile (gray solid) of Eq.~(\ref{eq:wTH}), which has
a uniform interior and a sharp boundary. The dotted and dashed curves in
the left panels show the 1-halo and 2-halo terms, respectively, both
calculated with the tanh profile. 
We find that the 1-halo term dominates over most of the wavenumber range
shown, and that the differences between the tanh and top-hat profiles are
modest. Figure~\ref{fig:pge_z_sweep} compares the redshift evolution of the total
reionization contribution in the fixed bin $0.3<k<0.6\,\mathrm{Mpc}^{-1}$
for two quasar spectral slopes,
$\alpha=2.0$ and $2.3$, discussed in Sec.~\ref{sec:background}.
The curves suggest that the two models can be separated most easily at intermediate redshifts.

We now use a Fisher forecast to quantify how well the helium bubble and gas contributions can
be separated. We model the galaxy--electron power spectrum as
\begin{equation}
 P_{ge}(k_S,z)=A_{\rm He,1h}P_{ge}^{\rm reion,1h}(k_S,z)
          +A_{\rm He,2h}P_{ge}^{\rm reion,2h}(k_S,z)
          +A_{\rm bg}P_{ge}^{\rm gas}(k_S,z).
 \label{eq:fisher_gas_model}
\end{equation}
Here $P_{ge}^{\rm reion,1h}$ and $P_{ge}^{\rm reion,2h}$ are the 1-halo and 2-halo
contributions to $P_{ge}^{\rm reion}$, and $P_{ge}^{\rm gas}$ is the
ionized-gas background.
The three amplitudes have fiducial value one and are common to all
wavenumbers and redshifts. The helium amplitudes, $A_{\rm He,1h}$ and
$A_{\rm He,2h}$, allow the two reionization components to vary independently.
For the combined signal, we instead set
$A_{\rm He,1h}=A_{\rm He,2h}\equiv A_{\rm He}$. The background amplitude
$A_{\rm bg}$ rescales the entire ordinary-gas background, preserving the
relative strengths of its 1-halo and 2-halo terms. We treat it as a
nuisance parameter, marginalizing over it to account for uncertainty in
the background normalization. When forecasting either helium amplitude
separately, we also marginalize over the other helium amplitude, treating
it as an additional nuisance parameter for that measurement.
The spectral shapes and their redshift evolution, reionization history,
cosmology, galaxy occupation, and velocity normalization remain fixed.
This is a test of template distinguishability, not a forecast of the
underlying physical parameters. Assuming a Gaussian likelihood with a fixed fiducial covariance, we
compute the Fisher matrix using Eq.~(\ref{eq:fisher_g}), with $G(k_S,z)$
given by Eq.~(\ref{eq:G_photoz}), integrating over $2.6\le z\le5$ and $0.01\le k_S\le3\,{\rm Mpc}^{-1}$.
The redshift integral is sampled at 30 redshifts between $z=2.6$ and $5.0$.
Only short modes with $1014\le k_S\chi(z)\le10815$, the multipole range of our
CMB and kSZ power-spectrum templates, contribute. This restricts $k_S$ to
$0.17$--$1.8\,{\rm Mpc}^{-1}$ at $z=2.6$ and $0.13$--$1.4\,{\rm Mpc}^{-1}$ at $z=5$.

\begin{figure}[htbp]
\centering
\includegraphics[width=\linewidth]{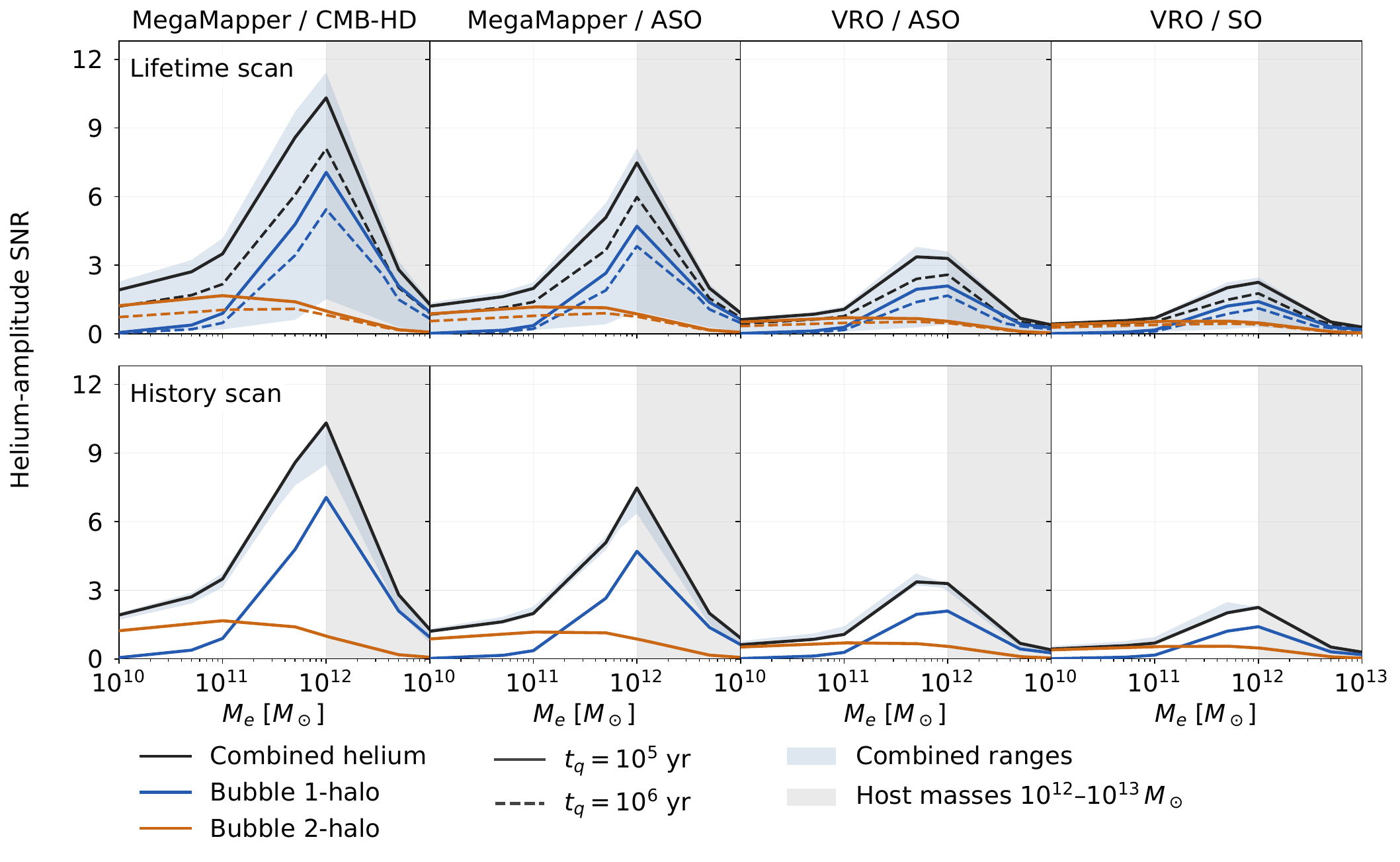}
\caption{Helium-reionization SNR versus minimum quasar host mass
$M_e$ for MegaMapper/CMB-HD, MegaMapper/ASO goal, VRO/ASO goal, and
VRO/SO. The panels share a vertical scale and include CMB, kSZ, and
instrument noise. Black curves show the combined helium template with a
free gas-background amplitude. Blue and orange curves show the 1-halo and
2-halo amplitudes from a three-parameter fit, each marginalized over the
other helium amplitude and the gas amplitude. Solid curves use
$t_q=10^5$ yr; dashed curves in the top row use $t_q=10^6$ yr.
Top: the light-blue band spans the combined SNR for the five sampled
lifetimes $10^4$--$10^8$ yr with this history. Bottom: the band spans the
combined SNR for the six completion-compatible histories listed in the
text, with $t_q=10^5$ yr. The bands show model ranges, not confidence
intervals, and do not describe the separate components. Gray shading marks
$10^{12}\le M_e/M_\odot\le10^{13}$. }
\label{fig:snr_lifetime}
\end{figure}

In Figure~\ref{fig:snr_lifetime} we show the helium SNR as a function of the
minimum quasar host mass $M_e$ for four survey combinations.
In the upper panels, the ``lifetime scan'', we vary the duration $t_q$
of individual quasar episodes while fixing the spectral slope $\alpha=2.3$ and the clumping factor $\bar C=2$.
This changes the bubble-size distribution while keeping the mean fraction
of doubly ionized helium unchanged at every redshift. We choose
$\alpha=2.3$ and $\bar C=2$ because this reionization history gives high
forecast SNRs over the range of minimum quasar host masses $M_e$ motivated
by clustering measurements, as discussed in Sec.~\ref{sec:discussion}.
In contrast, in the lower panels, the ``history scan'', we vary the start and duration
of helium reionization by changing $\alpha$ and
 $\bar C$.
Here we fix $t_q=10^5$ yr, our adopted optimistic benchmark. Shorter episodes
produce a narrower bubble-size distribution, with less ionized volume in large bubbles
whose window functions suppress small-scale power (Sec.~\ref{ssec:bubble_volume_pdf}).
We consider histories that complete reionization within
$2.5\le z\le3.0$, bracketing the completion near $z\simeq2.7$
inferred from the He\,II Ly$\alpha$ forest (Sec.~\ref{sec:background}).
The six sampled $(\alpha,\bar C)$ pairs are $(2,2)$, $(2,3)$, $(2,4)$,
$(2,5)$, $(2.3,1)$, and $(2.3,2)$.
In both rows, the black curves (``combined helium'') assume
$A_{\rm He,1h}=A_{\rm He,2h}\equiv A_{\rm He}$ and show
$\mathrm{SNR}=1/\sigma(A_{\rm He})$, marginalized over $A_{\rm bg}$;
the blue curves (``bubble 1-halo'') show $\mathrm{SNR}=1/\sigma(A_{\rm He,1h})$,
marginalized over $A_{\rm He,2h}$ and $A_{\rm bg}$; and the orange curves
(``bubble 2-halo'') show $\mathrm{SNR}=1/\sigma(A_{\rm He,2h})$, marginalized
over $A_{\rm He,1h}$ and $A_{\rm bg}$. The bands show the range of combined SNR across
five sampled lifetimes between $10^4$ and $10^8$ yr in the upper panels
and the six histories above in the lower panels.

The full kSZ observable $K(z) P_{ge}(k,z)$ is sensitive to helium reionization in two ways: via the mean ionization fraction $\bar x_{\rm He}$ \cite{Hotinli:2022jna}, and via the new term $P_{ge}^{\rm reion}(k,z)$ studied in this paper, which contains information on bubble morphology.
Combining Eqs.~(\ref{eq:epsilon_def}) and (\ref{eq:K_def}), we can write:
\begin{equation}
K(z) P_{ge}(k,z) = 
-T_{\rm CMB} \, \sigma_T \, \bar n_e^{\rm tot} (1+z)^2 e^{-\tau(z)}
 \Big( (1-\epsilon) + \epsilon \bar x_{\rm He}(z) \Big)
 \Big( P_{ge}^{\rm gas}(k,z) + P_{ge}^{\rm reion}(k,z) \Big)
\end{equation}
% The full kSZ observable also carries mean-ionization information.
% On large scales,
% $KP_{ge}^{\rm 2h}\propto e^{-% \tau}\beta_g(\bxtot\beta_e+\epsilon\beta_{\rm He})P_{\rm lin}$,
% including the ordinary-density response through
% $K\propto\bxtot e^{-\tau}$ \cite{Hotinli:2022jna}.
Our template fits hold the history $\bar x_{\rm He}(z)$ fixed and do not count its contribution to $K(z) P_{ge}(k,z)$ as signal. 
Extracting it would require varying the
full observable $K(z)P_{ge}(k,z)$ with physical reionization parameters
and uncertainties in gas, galaxy bias, and velocity normalization.
We leave that joint analysis to future work.

\section{Discussion}
\label{sec:discussion}

We predict a helium-reionization contribution to the small-scale galaxy--electron power spectrum, $P_{ge}$, which can be probed through kSZ tomography with upcoming galaxy surveys and CMB experiments. A crucial point of discussion is how sensitively our forecasts depend on quasar parameters and how realistic our adopted parameter choices are:

\begin{itemize}
    \item \textbf{Clumping factor $\bar{C}$ and spectral slope $\alpha$:}   
   In our model, the duration of helium reionization is regulated by the IGM clumping factor $\bar{C}$ and the adopted recombination rate coefficient $\mathcal{A}_{\rm B}$ through Eq.~(\ref{eq:dxe_dt}), and by the far-UV spectral index $\alpha$ through Eq.~(\ref{eq:Ngammadot}). Altering these quantities changes the balance between ionizations and recombinations. Early work motivated by hydrogen reionization adopted clumping factors up to $\bar C=3$, together with the no-recombination limit $\bar C=0$ \cite{Furlanetto:2007mg}. We explore $1\leq\bar C\leq5$, motivated by the clumping factors of order a few found in simulations of ionized helium \cite{Jeeson_Daniel_2014}. Estimates of $\alpha$ range from $\alpha=1.76\pm0.12$ for the composite spectrum ($1.57\pm0.17$ for radio-quiet quasars) \cite{telfer2002} to $\langle\alpha\rangle=1.7\pm0.6$ \cite{Lusso_2015}. Matching the He\,II forest completion redshift within our model favors the softer slopes $\alpha\simeq2.0$--$2.3$, which lie within the $1\sigma$ range of Ref.~\cite{Lusso_2015}; our optimistic model adopts $\alpha=2.3$ and the case-B coefficient of Sec.~\ref{sec:background} as modeling assumptions. Higher clumping delays completion, so more of the bubble-dominated epoch falls within the survey redshift range.

    \item \textbf{Episodic quasar lifetime $t_q$:}
    The lifetime of a quasar, \( t_q \), is highly uncertain—spanning estimates that differ by several orders of magnitude. It is also unclear whether most quasars remain luminous during a single, continuous accretion episode, or instead experience multiple, shorter bursts of activity (for a review, see \cite{Martini:2003}). Our bubble-size prescription is sensitive to the duration of an individual bright episode, rather than the total duty-cycle-integrated luminous time. For simplicity, we adopt a fixed episodic quasar lifetime, independent of luminosity, and explore the broad range \(10^{4}\)–\(10^{8}\,\mathrm{yr}\) discussed in the literature \cite{Kakiichi2022}.

    Proximity zones measure how long a quasar has been shining before it is observed; inferring the full duration of an episode requires a population model, with individual measurements spanning a wide range \cite{Onorato2025, Satyavolu2023, Khrykin2019, Worseck2021}. Extended Ly$\alpha$ nebulae provide independent lower limits on the time since quasar turn-on from their light-travel extent \cite{Durovcikova2025}. Clustering and number-density estimates instead constrain a duty cycle and, with further assumptions, the total luminous time across possibly many episodes \cite{Haiman2000, Martini:2000, Shankar2010}. These timescales describe different aspects of quasar activity, although their inferred ranges can overlap.

    The He\,II proximity-zone analysis of Khrykin et al.~\cite{Khrykin2021} infers a broad lognormal distribution of episode lifetimes at $z\sim3$--$4$, with $\langle\log_{10}(t_q/{\rm Myr})\rangle=0.22^{+0.22}_{-0.25}$ and width $0.80^{+0.37}_{-0.27}$ dex. The central parameters give a median lifetime of $1.7$ Myr. We adopt $t_q=10^5$ yr as an optimistic benchmark, approximately $1.5$ standard deviations below the centre of this distribution. We also consider $t_q=10^6$ yr, closer to the inferred median, and explore the broader lifetime range to assess the sensitivity of our forecasts.

    Within our prescription, varying $t_q$ while holding the QLF and other model parameters fixed leaves the mean ionized fraction and mean effective bubble volume per host unchanged, but alters the bubble-size distribution. Longer episodes place more ionized volume in large bubbles, suppressing small-scale power through their window functions. Shorter episodes therefore produce the more optimistic forecasts.
    
    \item \textbf{Mass threshold $M_e$:} In our model, we set a threshold halo mass in the quasar HOD of Eq.~(\ref{eq:quasar_hod}), $M_e$, above which a halo can support a quasar. We do not assume any further dependence of quasar luminosity on host halo mass, for example larger halo masses hosting more luminous quasars. Since a single halo can host multiple quasars, increasing $M_e$ causes larger ionized bubbles to form around individual halos due to the combined contribution of multiple quasars. However, because our statistic is most sensitive to smaller bubbles on $\sim \mathrm{Mpc}$ scales, this reduces the SNR. Conversely, if $M_e$ drops well below $M_{\rm thr}$, the characteristic halo mass of survey galaxies in the HOD of Eq.~(\ref{eq:hod}), the SNR is again suppressed. For the optimistic history and lifetime, the known-gas SNR peaks at the sampled thresholds $M_e=10^{12}M_\odot$ for MegaMapper/CMB-HD and $M_e=5\times10^{11}M_\odot$ for VRO/ASO goal, comparable to the galaxy host thresholds contributing to the signal.

Clustering and CMB-lensing studies infer quasar host masses broadly around $10^{12}$--$10^{13}M_\odot$, with the inferred mass depending on redshift, sample selection, and halo prescription \cite{Shen2009, Shen2013, Krolewski2015, Eilers:2024xus, Geach2019}. Our $M_e$ is a minimum mass, so a quoted typical host mass cannot be compared directly. We instead compare the measured DESI quasar bias \cite{Charles2026} with the abundance-weighted mean halo bias above $M_e$, as implied by our HOD in Eq.~(\ref{eq:quasar_hod}). This comparison suggests minimum masses of a few $10^{12}M_\odot$ within our halo prescription. We therefore explore the broader range $10^{12}\le M_e/M_\odot\le10^{13}$ to illustrate the sensitivity to host occupation. Taking each threshold to be independent of redshift, including beyond the DESI redshift range, is a modeling assumption. DESI also detects weak luminosity dependence \cite{Charles2026}, which our luminosity-independent occupation does not capture. Including fainter quasars in our luminosity function does not change this model's predicted host bias.

\end{itemize}

Our forecasts indicate that helium-reionization contributions may be
detectable for favorable quasar parameters, provided the ordinary-gas background
can be modeled sufficiently accurately. In particular, for our adopted
ordinary-gas model, the helium-reionization template retains most of its
detectability when a single common background normalization is fitted (Fig.~\ref{fig:snr_lifetime}).
These separation tests assume known spectral shapes and redshift evolution;
uncertainties that alter either would require additional modeling. Future work
could assess how residual foregrounds, the noise cost of foreground cleaning,
and foreground-induced biases affect the detectability forecasts. It could
also explore mean-ionization information in the full kSZ observable as a
complementary constraint, as suggested in Sec.~\ref{sec:gas_fisher}.
\par

\begin{acknowledgments}
We thank Neha Anil Kumar, Mesut Çalışkan, Selim Hotinli, Matt McQuinn and Daniel Mortlock for useful discussions. Research at the Perimeter Institute is supported in part by the Government of Canada through the Department of Innovation, Science and Economic Development Canada and by the Province of Ontario through the Ministry of Colleges and Universities. AM is supported by grant NSF PHY-2309135 to the Kavli Institute for Theoretical Physics (KITP) and grant 7392 from the Moore Foundation. AM's research is also funded by the Gordon and Betty Moore Foundation through Grant GBMF13916 to the University of California, Santa Barbara.
\end{acknowledgments}

\bibliographystyle{h-physrev}
\bibliography{main}

\appendix

\section{Derivation of the bubble-volume distribution $P_0$}
\label{app:PbR}

In this appendix we derive Eq.~(\ref{eq:P0_def}) for $P_0(M,V_b^{\rm eff})$ from the quasar Poisson rate $N(M,V_q^{\rm eff})$. We leave $M$ implicit and write $V$ and $V_q$ for effective volumes, $P(V)\equiv P_0(M,V)$, and $N_q(V_q)\equiv N(M,V_q)$. The total volume is $V=\sum_q V_q$, and the number of episodes in $[V_q,V_q+dV_q]$ is Poisson with mean $N_q(V_q)dV_q$. The overlap rescaling to $P_b$ is applied afterward through Eq.~(\ref{eq:overlap_factor}).

We begin by defining the expected number of quasar bubbles per halo as:
\begin{equation}
    N_q^{\rm tot} = \int_{V_{\rm min}}^{V_{\rm max}} dV_q \, N_q(V_q) = \int_{V_{\rm min}}^{V_{\rm max}} dV_q \,  \frac{1}{\bar n_h}\frac{dn_q}{dV_q}
\end{equation}
where $N_q(V_q)$ is the mean number of quasar episodes per halo per unit effective volume, $dn_q/dV_q$ is their comoving number density per unit effective volume, and $\bar n_h$ is the number density of halos above $M_e$.

In the limit $N_q^{\rm tot} \ll 1$, at most one bubble can exist in a given halo. 
The probability distribution for the total bubble volume is then
\begin{equation}
P(V) = (1 - N_q^{\rm tot})\,\delta(V) + N_q(V),
\end{equation}
where the first term corresponds to the probability that the halo hosts no quasar bubble, and the second term gives the probability $N_q(V)\,dV$ that the halo hosts a single bubble with volume in the range $[V,V+dV]$.

To handle multiple bubbles per halo, we build up the distribution incrementally. We define $P(V, V_{\rm thr})$ as the probability distribution of total bubble volume $V$ in a single halo, adding up episodes with individual volumes $V_{\rm min} \leq V_q \leq V_{\rm thr}$.
Starting with no bubbles at $V_{\rm thr} = V_{\rm min}$:
\begin{equation}
P(V, V_{\rm min}) = \delta(V), \quad \tilde{P}(\mu, V_{\rm min}) = 1
\end{equation}
where $\tilde{P}(\mu)$ is the Fourier transform of $P(V)$.
As we increase $V_{\rm thr} \to V_{\rm thr} + dV_{\rm thr} $, the distribution becomes the following convolution:
\begin{equation}
    P(V, V_{\rm thr}+dV_{\rm thr}) = P(V, V_{\rm thr}) \ast \left[ \left(1-N_q(V_{\rm thr})\,dV_{\rm thr}\right)\,\delta(V) + N_q(V_{\rm thr})\,dV_{\rm thr}\,\delta(V-V_{\rm thr}) \right]
\end{equation}
Taking the Fourier transform:
\begin{equation}
\tilde{P}(\mu, V_{\rm thr}+dV_{\rm thr}) = \tilde{P}(\mu, V_{\rm thr}) \cdot  \left[ \left(1-N_q(V_{\rm thr})\,dV_{\rm thr}\right) + N_q(V_{\rm thr})\,dV_{\rm thr}\,e^{-i \mu V_{\rm thr}} \right]
\end{equation}
The logarithmic derivative with respect to $V_{\rm thr}$ gives:
\begin{equation}
\frac{\partial \ln \tilde{P}(\mu, V_{\rm thr})}{\partial V_{\rm thr}} = N_q(V_{\rm thr})\left[ e^{-i \mu V_{\rm thr}}-1 \right]
\end{equation}
Integrating from $V_{\rm min}$ to $V_{\rm max}$:
\begin{equation}
    \tilde{P}(\mu, V_{\rm max}) = \exp{\left[ \int_{V_{\rm min}}^{V_{\rm max}} dV_{\rm thr} N_q(V_{\rm thr})\,\left(e^{-i \mu V_{\rm thr}}-1 \right) \right]}
\end{equation}
This is the characteristic function of a compound Poisson distribution---a sum of independent, Poisson-distributed bubbles with volume distribution $N_q(V)$.
The real-space probability distribution is obtained via the inverse Fourier transform:
\begin{equation}
    P(V) = \int \frac{d\mu}{2\pi}\,e^{i \mu V} \tilde{P}(\mu, V_{\rm max})
\end{equation}
This gives the probability distribution $P(V)$ for the total bubble volume in a single halo, accounting for all possible bubble sizes and multiplicities.

\section{Ordinary-gas contribution to $P_{ge}$}
\label{App:pgetot}

We model the ordinary-gas contribution as the sum of 1-halo and 2-halo terms. For the halo profiles, we use the empirical
fit to the \textsc{Simba} hydrodynamical simulations of
Sorini et al.~\cite{Sorini:2024qkh},

\begin{equation}
\rho_{\rm gas}(r \mid M,z)
= \rho_c^{\rm com}(z)\,A_{\rm gas}(M,z)
\left( \frac{r}{R_{200c}(M,z)} \right)^{-\eta(M,z)},
\qquad
0.05R_{200c} \le r \le R_{200c}.
\end{equation}
Here $r$ and $R_{200c}$ are comoving radii, $\rho_{\rm gas}$ is a comoving density, and $\rho_c^{\rm com}(z)\equiv\rho_c(z)/(1+z)^3$ with $\rho_c(z)=3H^2(z)/(8\pi G)$ the physical critical density. Thus $kr$ is dimensionless for comoving $k$. The profile parameters obey \(\eta(M,z)=\eta_0(M)(1+z)^{\beta_{\rm gas}(M)}\) and
\(\log_{10}A_{\rm gas}(M,z)=\log_{10}A_{{\rm gas},0}(M)+\alpha_{\rm gas}(M)\log_{10}(1+z)\), with mass-dependent
coefficients given by polynomial fits in \(\log_{10}(M/M_{\rm ref})\) as
reported in Ref.~\cite{Sorini:2024qkh}, with $M_{\rm ref}=10^{12.5}M_\odot$. The gas-profile coefficients $\alpha_{\rm gas}$ and $\beta_{\rm gas}$ are distinct from the quasar SED slope $\alpha$ and photon conversion factor $\beta$. The gas mass within the fitted radial interval is
\begin{equation}
M_{\rm baryon}(M,z)
= \int 4\pi r^2\,\rho_{\rm gas}(r \mid M,z)\,dr.
\end{equation}
We restrict profile evaluation to $5\times10^{11}\le M_{200c}/M_\odot\le10^{14}$, within the mass calibration range of Ref.~\cite{Sorini:2024qkh}. Our halo masses are virial, so for the profile shape and this mass window we convert them to $M_{200c}$ assuming an NFW profile with the concentration of Ref.~\cite{Duffy2008}. The fits are calibrated for $0\le z\le4$; where needed our forecasts continue them to $z=5$, and near $10^{14}M_\odot$ the fitted slope $\eta$ becomes small. Such rare, massive halos carry little weight in the spectra. We use the fit for the radial shape only: its amplitude cancels when normalizing $u_e$ below. The implemented gas weight is $M/\bar\rho_m$, equivalent to assigning the cosmic baryon fraction to each halo, rather than using the fitted $M_{\rm baryon}/\bar\rho_{\rm baryon}$, with $\bar\rho_{\rm baryon}$ the mean comoving baryon density. Thus these spectra do not encode a calibrated gas-retention fraction.

\par\noindent The normalized electron Fourier profile is
\nopagebreak[4]
\begin{equation}
u_e(M,k,z)
= \frac{1}{M_{\rm baryon}(M,z)}
\int 4\pi r^2\,
\frac{\sin(kr)}{kr}\,
\rho_{\rm gas}(r \mid M,z)\,dr.
\end{equation}
The gas calculation uses
\begin{equation}
P_{ge}^{\rm gas,1h}
=\int_{M_{\rm min}}^{M_{\rm max}}dM\,n(M)\frac{\tNg(M,k)}{\bar n_g}
\frac{M}{\bar\rho_m}u_e(M,k),
\label{eq:pge_gas_1h}
\end{equation}
\begin{align}
P_{ge}^{\rm gas,2h}
&=\beta_g(k)\,\beta_e^{\rm gas}(k)\,P_{\rm lin}(k),
\label{eq:pge_gas}\\
\beta_g(k)
&=\frac{1}{\bar n_g}\int dM\,n(M)b(M)\tNg(M,k),
\label{eq:beta_g_gas}\\
\beta_e^{\rm gas}(k)
&=\int_{M_{\rm min}}^{M_{\rm max}}dM\,n(M)b(M)\frac{M}{\bar\rho_m}u_e(M,k)
+\left[1-\int_{M_{\rm min}}^{M_{\rm max}}dM\,n(M)b(M)\frac{M}{\bar\rho_m}\right]
u_e(M_{\rm min},k),
\label{eq:beta_e_gas}
\end{align}
where $n(M)=dn_h/dM$ is the halo mass function, $\bar\rho_m=\Omega_m\rho_c(0)$ is the mean comoving matter density,
$M_{\rm min}$ and $M_{\rm max}$ are the virial masses corresponding to the edges of the $M_{200c}$ window
above at each redshift, and redshift
arguments are suppressed. The survey number density $\bar n_g$ also sets the galaxy
noise and is matched by the HOD. The galaxy kernel in
Eq.~(\ref{eq:beta_g_gas}) is the same as Eq.~(\ref{eq:beta_g}) and is integrated over
the full HOD mass range. The gas-profile calibration window does not impose a
cut on the survey's galaxy hosts: in the 2-halo term, the galaxy and electrons
occupy distinct halos, whose mass integrals are independent.

\begin{figure}[htbp]
\centering
\includegraphics[width=0.64\linewidth]{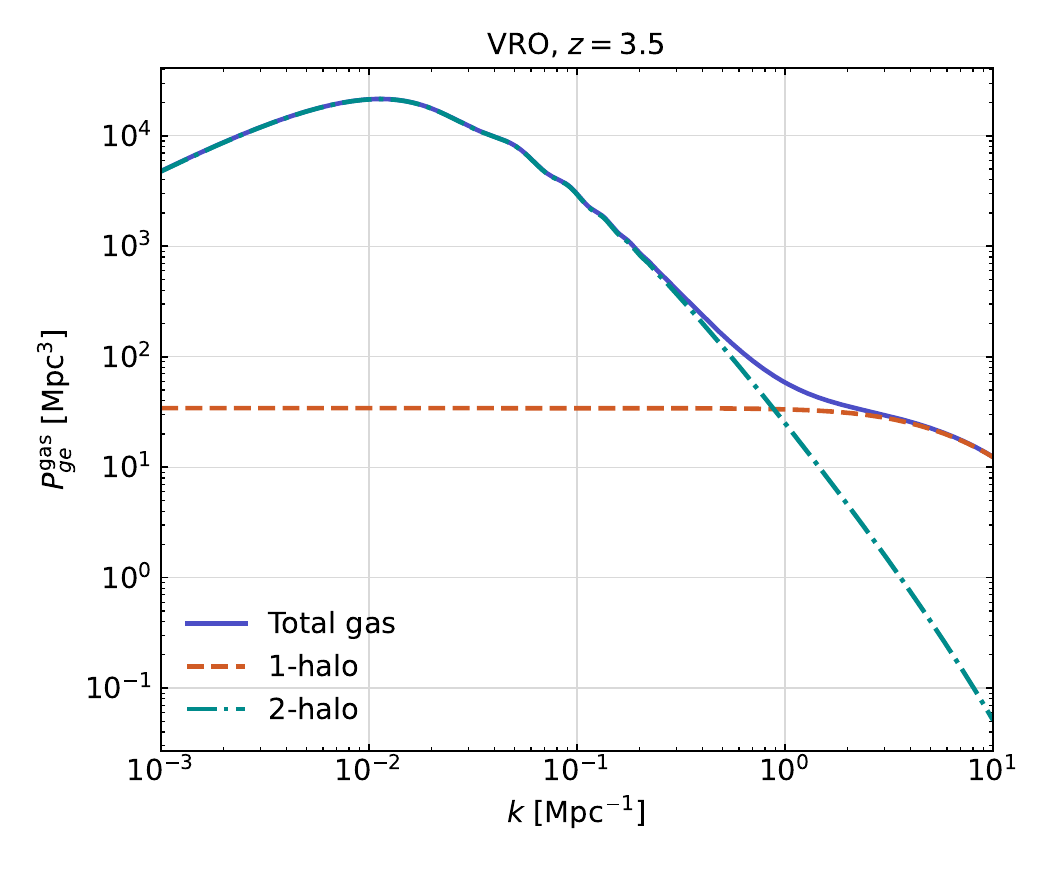}
\caption{Ordinary-gas galaxy--electron power spectrum from the Sorini
halo profiles for VRO at $z=3.5$. The dashed and
dot-dashed curves show the 1-halo and 2-halo terms, respectively. Their sum
gives the total gas spectrum (solid).}
\label{fig:sorini_gas}
\end{figure}

The second term of $\beta_e^{\rm gas}$ models the bias-weighted electron
contribution outside the calibrated mass window using the normalized profile at
$M_{\rm min}$. Since $u_e(M,k)\to1$ as $k\to0$, this prescription gives
$\beta_e^{\rm gas}(k)\to1$, restoring the large-scale normalization without
extrapolating the gas-profile fit to unresolved halo masses. We use the normalized
gas profiles without profile compensation; this electron completion is separate
from any modification of the 1-halo term at low $k$.
The total ordinary-gas spectrum is
\begin{equation}
P_{ge}^{\rm gas}(k)=P_{ge}^{\rm gas,1h}(k)+P_{ge}^{\rm gas,2h}(k).
\end{equation}
The 1-halo term includes only halos in the mass window and
approaches a constant as $k\to0$.
Figure~\ref{fig:sorini_gas} shows the two contributions and their sum for VRO
at $z=3.5$.

\end{document}